\documentclass[aps,prl,10pt,twocolumn,superscriptaddress,amsmath,amssymb,nofootinbib]{revtex4-2}

\usepackage{graphicx}
\usepackage{bm}
\usepackage{booktabs}
\usepackage{longtable}
\usepackage[dvipsnames]{xcolor}
\usepackage[colorlinks=true,linkcolor=MidnightBlue,citecolor=MidnightBlue,urlcolor=MidnightBlue]{hyperref}

\newcommand{\z}{\zeta}
\newcommand{\cL}{\mathcal{L}}

\newcommand{\avg}[1]{\langle #1\rangle}
\newcommand{\cbos}[1]{{\color{RoyalBlue!80!black}#1}}
\newcommand{\csrc}[1]{{\color{BrickRed}#1}}
\newcommand{\crr}[1]{{\color{ForestGreen!85!black}#1}}
\newcommand{\cext}[1]{{\color{DarkOrchid!75!black}#1}}
\newcommand{\bS}{\bar S}

\begin{document}

\title{AdS Virasoro-Shapiro Order 4: A New Hope}

\author{Simon Ekhammar} 
\affiliation{Department of Mathematics, King's College London, Strand, London WC2R 2LS, United Kingdom}
\author{Alessandro Georgoudis}
\affiliation{Department of Mathematics, City St George's, University of London, Northampton Square, London EC1V 0HB, United Kingdom}
\author{Nikolay Gromov}
\affiliation{Department of Mathematics, King's College London, Strand, London WC2R 2LS, United Kingdom}
\author{Tobias Hansen}
\affiliation{Department of Mathematical Sciences, Durham University, Stockton Road, Durham DH1 3LE, United Kingdom}

\begin{abstract}
We determine the fourth curvature correction to the four-graviton amplitude of type~IIB string theory on AdS$_5\times$S$^5$. Two complementary approaches recently yielded the third correction. Alday used the classical world-sheet saddle to simplify the integrand, while we supplemented the world-sheet bootstrap with additional integrability data. Here we combine these approaches and propose a model for one-loop fluctuations around the saddle. Together with further integrability data and conjectures about the angular dependence of the residues this allows us to fix the fourth correction. Our result reproduces the predictions of supersymmetric localisation. Our prediction for the fourth-order correction to the Konishi structure constant agrees to ten digits with an extrapolation of finite-coupling integrability data. The fact that the fourth correction followed so soon after the third gives us new hope that string theory on AdS$_5\times$S$^5$ is not only integrable but could be exactly solvable.
\end{abstract}
\maketitle

\section{Introduction}
The four-graviton amplitude of type~IIB string theory on AdS$_5\times$S$^5$, the AdS Virasoro-Shapiro amplitude, has attracted considerable attention recently. It is naturally expressed as an expansion around flat space,
\begin{equation}\label{eq:amp}
A(S,T)=\sum_{k\ge0}\lambda^{-k/2}A^{(k)}(S,T),
\end{equation}
where $S$ and $T$ are dimensionless Mandelstam variables and $\lambda=R^4/(\alpha')^2$ is the 't~Hooft coupling, with $R$ the AdS radius and $\sqrt{\alpha'}$ the string length. The world-sheet bootstrap proposed in~\cite{Alday:2022uxp,Alday:2022xwz,Alday:2023jdk,Alday:2023mvu} proceeds by constructing an ansatz for the integrand at each order based on transcendentality and fixing its free coefficients using independent input from, for example, integrability and supersymmetric localisation. Each successive order presents two challenges. The space of candidate integrands grows rapidly, and the residues of $A^{(k)}$ contain new averages over degenerate states that cannot be determined from lower orders.

The first two curvature corrections were determined with very little independent input~\cite{Alday:2022uxp,Alday:2022xwz,Alday:2023jdk,Alday:2023mvu}. The third correction proved considerably more challenging and was recently obtained using two complementary approaches~\cite{Alday:2026fac,A3letter}. In our previous work~\cite{A3letter}, we supplemented the ansatz with data from the quantum spectral curve (QSC)~\cite{Gromov:2013pga,Gromov:2014caa}, a slope of twist-two structure constants, a bound on the high-energy growth of the amplitude and the universality of the leading zeta values of the conformal data. Alday~\cite{Alday:2026fac}, on the other hand, constructed a more economical ansatz by factoring out an exponential determined by a classical world-sheet saddle. This factorisation lowers the maximum transcendental weight of the unknown part of the integrand from $3k$ to $2k$ at order $k$, drastically reducing the number of free parameters.

We propose to extend Alday's approach by incorporating one-loop fluctuations around the classical saddle. If these fluctuations determine the terms of weight $2k$ in the remainder at order $k$, only terms of weight at most $2k-1$ remain to be fixed. In this Letter, we implement this idea and show how it allows us to determine the fourth curvature correction with relatively little additional input from integrability. Our one-loop formula remains conjectural, but we provide strong evidence for its validity through consistency with known data and structural constraints. In particular, our solution reproduces the low-energy coefficients predicted by localisation and level-three QSC data. Our analytic prediction for the fourth-order correction to the Konishi structure constant agrees with an extrapolation of finite-coupling integrability data~\cite{Ekhammar:2026sli} to ten digits.%

\section{Factorised integrand}\label{sec:setup}

Following~\cite{Alday:2026fac}, each term of~\eqref{eq:amp} is a single integral over the sphere,
\begin{equation}\label{eq:Ak}
A^{(k)}=\frac{1}{U^{2}}\int\!\frac{d^2z}{\pi}\,|z|^{-2S-2}|1-z|^{-2T-2}\,G_k(S,T;z),
\end{equation}
where $U=-S-T$ is the third Mandelstam variable. The choice $G_0=1$ gives the flat-space amplitude. The generating function of the insertions factorises,
\begin{equation}\label{eq:fact}
\sum_{k\ge0}\frac{G_k}{\lambda^{k/2}}=e^{W}R,\quad
W=\sum_{j\ge1}\frac{W_{2j+1}}{\lambda^{j/2}},\quad
R=1+\sum_{k\ge1}\frac{R_k}{\lambda^{k/2}} .
\end{equation}
The coefficients $G_k$, $W_{2j+1}$ and $R_k$ are linear combinations of single-valued multiple polylogarithms $\cL_w(z)$, labelled by words $w$ in the letters $0,1$~\cite{Brown:2013gia}, with coefficients rational in $S,T$ and polynomial in odd zeta values.

Each coefficient $W_{2j+1}$ is real (symmetric under $z\leftrightarrow\bar z$), of pure weight $2j+1$ and homogeneous of degree $j+1$ in $(S,T)$. Moreover, $W$ is pointwise invariant under crossing,
\begin{equation}
W(S,T;z)=W(T,S;1-z)=W(U,T;1/z).
\end{equation}
$W$ can be found from the on-shell action of a classical bosonic saddle, and a recursive procedure was developed in~\cite{Alday:2026fac} which also presented $W_3,W_5,W_7$ explicitly.

The remainder $R$ has the form~\cite{Alday:2026fac}
\begin{equation}\label{eq:Rk}
R_k=\frac{1}{U^k}\sum_{w,\z}P_{w,\z}(S,T)\,\z\,\cL_w(z),
\end{equation}
where $\z$ runs over monomials in odd zeta values, including unity. Each polynomial $P_{w,\z}$ is homogeneous of degree equal to the total weight of $\z\,\cL_w(z)$, which is at most $2k$. Explicit expressions for $R_1,R_2,R_3$ were obtained in~\cite{Alday:2026fac} and, combined with $W$, reproduce precisely the third curvature correction found independently in~\cite{A3letter}.

Determining $A^{(4)}$ thus requires two new ingredients, $W_9$ and $R_4$. We can compute $W_9$ in closed form using the recursion of~\cite{Alday:2026fac}, leaving $R_4$ as the only unknown. A general ansatz of the form~\eqref{eq:Rk}, subject to reality and symmetry under the simultaneous exchange $S\leftrightarrow T$, $z\to1-z$, contains 1398 rational coefficients. Further constraints follow from the exchange $S\leftrightarrow U$, which acts as $z\to1/z$ and changes the measure by a factor $|z|^2$. Consequently, crossing symmetry is imposed up to total derivatives. Integrating by parts using the shift relations of~\cite{Alday:2025bjp} leaves 230 free coefficients. Fixing all of them using integrability and localisation data alone would be a formidable task. We therefore propose to further constrain the ansatz by computing the one-loop fluctuations around the classical saddle. As we will see, our proposal fixes the highest-weight part of $R_4$, leaving only 90 free coefficients.

At order $k$, the maximum transcendental weight left to determine thus decreases as
\[
3k \xrightarrow{\text{classical factorisation}} 2k
   \xrightarrow{\text{one-loop conjecture}} 2k-1\,.
\]

\section{One loop around the saddle}\label{sec:oneloop}

The classical saddle of~\cite{Alday:2026pij,Alday:2026fac} has proved remarkably effective in reducing the number of unknowns. Our aim is to inject further structural information from the world-sheet into the bootstrap, by dressing the saddle with its one-loop fluctuations. The proposal is quite natural, but we have not yet derived it from first principles and postpone this to future work. We base it on our knowledge of $A^{(3)}$ and on the ability of AI to experiment quickly with various options.

We first make precise what one loop means. It refers to fluctuations about the classical solution at fixed punctures; we work on the sphere throughout. To isolate their contribution in~\eqref{eq:fact}, set $g\equiv\lambda^{-1/2}$ and rescale $g\to\alpha g$, $(S,T,U)\to(S,T,U)/\alpha$. Every term in $W$ scales as $\alpha^{-1}$. By~\eqref{eq:Rk}, a term of weight $m$ in $g^kR_k$ scales as $\alpha^{2k-m}$. We denote the component of $F$ of transcendental weight $w$ by $[F]_w$. Only the highest-weight component $B_k\equiv[R_k]_{2k}$ survives in the prefactor as $\alpha\to0$. Thus, order by order in $g$,
\begin{equation}
e^W R\ \longrightarrow\ e^{W/\alpha}\big[B+O(\alpha)\big],
\qquad B\equiv 1+\sum_{k\ge1}g^kB_k.
\end{equation}
For instance, at second order the weight-six term $W_3^2/2$ comes from expanding the classical exponential. At the same curvature order the one-loop coefficient $B_2$ has weight four, consistent with the counting of~\cite{Alday:2026pij}.

\paragraph*{Structure of the conjecture.}
As in any saddle-point approximation, the classical exponential is multiplied by a prefactor, and we expect
\begin{equation}\label{eq:prefactor}
B=\underbrace{\csrc{\mu_*}\,\cext{\mathcal V_*}}_{\text{\csrc{measure} and \cext{vertices}}}\;
\underbrace{\sqrt{\frac{\crr{\det\mathcal H_{\rm F}}}{\cbos{\det\mathcal H_{\rm B}}}}}_{\text{Gaussian fluctuations}},
\end{equation}
where $\mathcal H_{\rm B,F}$ are the bosonic and fermionic fluctuation operators. In principle, all these ingredients should be calculable within the pure-spinor formalism~\cite{Berkovits:2000fe,Alday:2026xfe}. The starting point is the world-sheet representation of the four-point correlator of dimension-two half-BPS operators, schematically
\[
\left\langle\prod_{i=1}^4\mathcal O_2(P_i,Y_i)\right\rangle
\sim\int d^2z\,\left\langle\prod_{i=1}^4
{:}\mathcal V_i(P_i,Y_i;z_i){:}\right\rangle_{\rm ws}.
\]
The null vectors $P_i$ specify the boundary points. For $(z_1,z_2,z_3,z_4)=(0,z,1,\infty)$ we choose null polarisations $Y_1=Y_3$, $Y_2=Y_4$, $Y_1\cdot Y_2=1$~\cite{Alday:2026pij}. Writing the bulk-to-boundary factor $[-2P_i\cdot\mathsf X(z_i)]^{-2}$ in each vertex in Schwinger form gives a linear source $p_i=2r_iP_i$ for the AdS embedding $\mathsf X$, with measure $r_i\,dr_i$~\cite{Alday:2026pij}.

A full calculation at fixed $z$ is, however, rather involved, and we proceed heuristically, guided by crossing symmetry and the known lower-order amplitudes.

\begin{figure}[tb]
\centering
\includegraphics[width=\columnwidth]{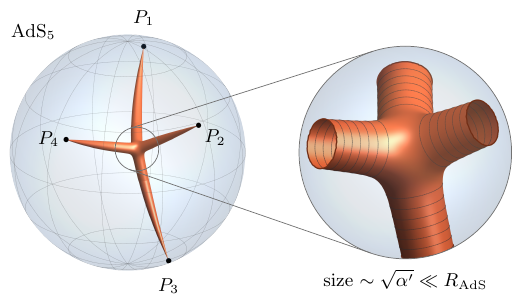}
\caption{Schematic world-sheet in AdS$_5$, ending at the boundary points $P_i$. The region where the four tubes join, magnified on the right, is of string size and centred at the reference point $\mathsf X_\star$.}
\label{fig:ws}
\end{figure}
\paragraph*{The classical saddle.}
To compute the one-loop prefactor we need the action away from the saddle. Following Refs.~\cite{Alday:2026pij,Alday:2026fac}, we decompose $\mathsf X$ at a reference point $\mathsf X_\star$ on the AdS hyperboloid (Fig.~\ref{fig:ws}),
\[
\mathsf X=\varrho\,\mathsf X_\star+\sqrt{\alpha'/2}\,\mathbf q,\qquad
\mathsf X_\star\cdot\mathbf q=0 .
\]
We impose $\mathsf X^2=\mathsf X_\star^2=-R^2$ with a multiplier field $V$. With $K=-\partial\bar\partial$ and $\langle a,b\rangle=\int(d^2u/\pi)\,a(u)\cdot b(u)$, the AdS action reads
\begin{align}\label{eq:SV}
 S_V={}&\cbos{\tfrac12\langle\mathbf q,K\mathbf q\rangle
 -\tfrac1g\langle\varrho,K\varrho\rangle} \nonumber\\
 &\cbos{{}-\tfrac1g\big\langle V,\varrho^2-1-\tfrac g2\mathbf q^2\big\rangle}
 \csrc{{}-\sum_i p_i\cdot\mathsf X(z_i)}.
\end{align}
At fixed Lagrange multiplier $V$ the integral over $\varrho$ and $\mathbf q$ is Gaussian. The sources then enter only through the propagator $\mathcal G=(K+V)^{-1}$ between the punctures and the normal profile $c=1-\mathcal GV$ of the string at them. Integrating over the strengths $r_i$ and the reference point, and writing the Borel transform and the contact integral as integrals over two numbers $\beta,\nu$, gives the exponent $\Phi[V,\nu,\beta]/\alpha$, \eqref{eq:Phi}. Extremising in all three variables at fixed $z$ gives $\Phi_*=-SL_0-TL_1+W$, where $L_0=\log|z|^2$ and $L_1=\log|1-z|^2$. Solving the saddle equations order by order~\cite{Alday:2026fac}, we obtain $W_9$.

\paragraph*{A conjecture for the prefactor.}
Since the action scales as $1/\alpha$, fluctuations of order $\sqrt\alpha$ have a finite quadratic action. The prefactor consists of the Gaussian integrals over these fluctuations and of the measure and the vertices evaluated on the saddle. We conjecture that four contributions suffice for $C\equiv\log B$,
\begin{align}\label{eq:gauss}
C={}&\csrc{C_{\rm sc}}\cbos{{}-\tfrac12{\rm Tr}'\log(\mathcal O K^{-1})}
 \crr{{}+\tfrac12{\rm Tr}\log(1-\sigma\mathcal K_{\rm RR})}\cext{{}+H_{\rm ext}}.
\end{align}
The colours follow~\eqref{eq:prefactor} and~\eqref{eq:SV}. Apart from the coupling $\sigma$, the only free parameters are three coupling-independent coefficients in the measure, one per pair of finite punctures.

\csrc{\emph{Saddle variables.}} The multiplier $V$ and the numbers $\nu,\beta$ fluctuate. The sources see $V$ only through the propagators between the three punctures at finite locations and the normal profile of the string at them. These are six numbers, so together with $\nu,\beta$ the Hessian reduces to an $8\times8$ matrix. $C_{\rm sc}$ is its determinant together with the measure on the saddle.

\cbos{\emph{Tangent bosons.}} Integrating over the fluctuation of $V$ imposes $\mathsf X\cdot\delta\mathsf X=0$ (App.~C of \cite{Alday:2026pij}), leaving five bosons tangent to AdS$_5$. As in the background-field method, their operator $\mathcal O$ contains a connection that transports the tangent frame along the classical string and a curvature term quadratic in its currents. Expanded in the curvature, the logarithm is a sum of traces of products of propagators, the one-loop diagrams of the world-sheet theory. The prime means that two classes of these traces are dropped: those with a single propagator, which returns to the point where it started, and those in which every propagator is differentiated with $\bar\partial$.

\crr{\emph{Ramond--Ramond flux.}} The five-form flux couples the left and right fermionic currents bilinearly~\cite{Berkovits:2000fe}. Treating them as free fields with this coupling gives a Pfaffian, hence the factor $+\tfrac12$. The kernel $\mathcal K_{\rm RR}$, defined in the End Matter, encodes the contractions of the currents with one another and with the external states. We fix $\sigma^2$ by assuming that the mixing of the two chiralities generates AdS translations. A current propagates to another current or to an external state, where it absorbs that state's momentum, rotated on the right by the spinor transport along the string.

\cext{\emph{External states.}} In flat space the polarisations give the factor $U^2$ of the Mandelstam variable $U=-S-T$, one $U$ from each chirality ((B.3) of \cite{Alday:2026pij}). On the saddle the invariants seen by the left chirality are the residues of the phase,
\begin{equation}
\partial_z\Phi_*=-\frac{S_L}{z}-\frac{T_L}{z-1},
\end{equation}
which depend on $z$; the right chirality sees those of $\partial_{\bar z}\Phi_*$. Defining $U_j=-S_j-T_j$ for $j=L,R$, we assume that the flat-space factor keeps its form, with each chirality using its own invariants, so that $U^2$ becomes $U_LU_R$. In addition, the left and right spinor states are no longer aligned, and their overlap gives a second factor, which starts at order $g^2$. Both are written out in the End Matter,~\eqref{eq:frames}.

We emphasise that the pure-spinor action motivates these ingredients, but we have neither derived them from first principles nor established their completeness. We assume that no further Jacobian, ghost, contact or vertex contributions survive at weight $2k$.

\paragraph*{Tests at lower orders.}
We now fix the three remaining parameters in $C$ and test our proposal against the known curvature corrections. Flat space fixes $B_0=1$. At first order, crossing symmetry fixes two of the three parameters, and we recover the known $B_1$. The remaining parameter first enters at second order, where adjusting it suffices to reproduce all 82 terms of the known $B_2$~\cite{Alday:2023jdk,Alday:2023mvu,Alday:2026fac}.

With all parameters fixed, our proposal reproduces all 480 terms of $B_3=[R_3]_6$ in the $T,U$ basis~\cite{Alday:2026fac,A3letter}. This is the most stringent of the lower-order tests, since no parameter is left to adjust. We should stress, however, that the first three corrections were already known when we built the model, and that the prescriptions used to evaluate it (End Matter) were chosen with this knowledge. All tests of $A^{(4)}$, including the Konishi structure constant and localisation, are independent of it.

\paragraph*{Fourth order.}
We write $F\big|_x$ for the coefficient of the monomial $x$ in $F$ and set $C_k\equiv C\big|_{g^k}$. Only $C_4$ is new in $B_4=C_4+C_1C_3+\tfrac12 C_2^2+\tfrac12 C_1^2C_2+\tfrac1{24}C_1^4$. We evaluate $C_4$ at $T/U=-1/3$, keeping $z$ arbitrary. Crossing symmetry then allows us to reconstruct its full kinematic dependence.

\paragraph*{Crossing.}
Under $z\to1/z$ the measure in~\eqref{eq:Ak} acquires a factor $|z|^2$. Removing $z$ and $\bar z$ by integration by parts shifts the two chiral factors of $U$ separately~\cite{Alday:2025bjp,Alday:2026fac}. At leading order in $\alpha$ the derivatives act on the exponential. Hence the combination
\begin{equation}\label{eq:P}
P=\frac{U_L U_R}{U^2}B
\end{equation}
is crossing invariant. The factor $U_LU_R/U^2$ here comes from the measure, in addition to the one in $B$ from the external states. By~\eqref{eq:Rk} the only possible pole of $P_k\equiv P\big|_{g^k}$ is at $U=0$. Crossing would require a pole at $S=0$ as well. Thus $P_k$ is a homogeneous polynomial of degree $k$. For instance, $P_1=-\tfrac43(SL_0^2+TL_1^2+2UL_0L_1)$.

At $U=1$ the crossing orbit of $T/U=-1/3$ gives six values of $P_4$. Five determine the quartic and the sixth agrees for every component. A separate symbolic computation confirms reality and crossing. We find 6, 39, 219 and 1135 terms in $P_1,\ldots,P_4$, respectively, and 2514 in $B_4$. Crossing alone cannot exclude a missing crossing-invariant term. We therefore test $B_4$ against an independent bootstrap calculation.

\paragraph*{Bootstrap.}
Without one-loop input the independent bootstrap below fixes 75 of the 140 parameters of $B_4$ left by crossing. Adding the structural rules on the remainder raises this number to 92, leaving 48 combinations untested. In this system 1573 of the 2727 coefficients of $U^4B_4$ in the $S,T$ basis are fixed individually. All agree with the model modulo a prime. We use the full conjecture~\eqref{eq:gauss} in what follows, reducing the number of free parameters in $R_4$ from 230 to 90.

\section{Conformal data}\label{sec:data}

By crossing it suffices to match the poles at string levels $S=\delta=1,2,\ldots$ to the operator product expansion (OPE) of the dual theory. For each exchanged operator of spin $\ell$ and twist $\tau=\Delta-\ell$ we write at strong coupling
\begin{equation}\label{eq:strongOPE}
\medmuskip=3mu
\begin{aligned}
\Delta&=2\sqrt{\delta}\,\lambda^{1/4}-2
+\frac{\tau_2}{\lambda^{1/4}}+\frac{\tau_4}{\lambda^{3/4}}
+\frac{\tau_6}{\lambda^{5/4}}+\frac{\tau_8}{\lambda^{7/4}}+\cdots,\\
C_{\tau,\ell}^2&=\mathcal N_{\tau,\ell}\left(f_0+\frac{f_1}{\lambda^{1/4}}
+\frac{f_2}{\lambda^{1/2}}+\cdots+\frac{f_8}{\lambda^2}+\cdots\right).
\end{aligned}
\end{equation}
The normalisation factor $\mathcal N_{\tau,\ell}$ is given in~\cite{A3letter}. Cancellation of odd powers of $\lambda^{-1/4}$ in the amplitude fixes the odd $f_i$ in terms of lower orders. We denote the sum over states at fixed level and spin by $\avg{\cdots}_{\delta,\ell}$. Five new averages appear at each $(\delta,\ell)$ at this order, from $\avg{f_0\tau_2^4}$ at the fifth-order pole to $\avg{f_8}$ at the simple pole. Two of them play a special role below,
\begin{equation}\label{eq:MN}
M=\delta^2\avg{f_0\tau_2^4},\qquad N=\delta^{5/2}\big[\avg{f_2\tau_2^3+3f_0\tau_2^2\tau_4}\big]_0,
\end{equation}
where the subscript $0$ selects the rational part.

\begin{table}[tbp]
\caption{Free parameters of $R_4$ after each cumulative set of conditions, with $W_3,\dots,W_9$ and $R_1,R_2,R_3$ given. Steps below the rule rest on conjectures stated in the text.}
\label{tab:stages}
\begin{ruledtabular}
\begin{tabular}{lr}
Cumulative conditions & Free\\
\hline
Form~\eqref{eq:Rk}, reality, $S\leftrightarrow T$ & 1398\\
$S\leftrightarrow U$ crossing & 230\\
One-loop layer $B_4$~\eqref{eq:gauss} & 90\\
OPE form of the residues & 61\\
Single leading state, positivity at level two & 44\\
Slope, second trajectory & 38\\
\hline
Perfect square~\eqref{eq:square} and $\z_3$ rule & 29\\
$\tau_8$, $e_1$, level-two scalars & 18\\
Sums over zeros~\eqref{eq:traces}, $\delta\le12$ & 3\\
Lattice selection~\eqref{eq:lattice} & 0\\
\end{tabular}
\end{ruledtabular}
\end{table}

\paragraph*{Structural conditions.}
The residues must have the polynomial form predicted by the OPE, which leaves 61 coefficients. On the leading Regge trajectory, $\ell=2\delta-2$, a single state contributes at each level. The three highest-order poles involve only $f_{0,2,4}$ and $\tau_{2,4,6}$ and therefore follow from $A^{(1)},A^{(2)},A^{(3)}$; only the two lowest, which contain $\tau_8$ and $f_8$, remain free. At $(\delta,\ell)=(2,0)$ the lower orders give $\avg{f_0(\sqrt2\,\tau_2-8)^2}=0$, so by positivity only the state with $\sqrt2\,\tau_2=8$ couples at leading order, and $M=8^4\avg{f_0}$. Together these leave 44. Three further inputs leave 38: the exact small-spin slope of the twist-two dimensions~\cite{Basso:2011rs}, assuming as at lower orders that the $\lambda^{-3/2}$ term of $(\Delta+2)^2$ on the leading trajectory is polynomial in the spin; the conjectured shifts on the second trajectory, $\ell=2\delta-4$~\cite{A3letter,Julius:2024ewf}, with which the moments known from $A^{(3)}$ determine the individual weights $f_0$ and hence $M$ (End Matter); and positivity of the couplings $f_2$ of the remaining states at $(2,0)$, which the lower orders then force to vanish.

\paragraph*{Angular structure of the residues.}
The flat-space residue at level $\delta$ is a perfect square in the angular variable $c=1+2T/\delta$. With $q_\ell$ the Chebyshev polynomials $U_\ell(c)/(\ell+1)$ and $\sigma_\ell=\ell(\ell+2)/4-1$, we conjecture that this persists for the generating function of the leading moments,
\begin{equation}\label{eq:square}
\sum_{\ell,a}q_\ell(c)\,f_{0}^{a}\,e^{\,t(\sqrt\delta\,\tau_2^{a}+\sigma_\ell)}=Q(t,c)^2,
\end{equation}
with $Q$ a polynomial of degree $\delta-1$ in $c$, where $a$ labels the states. Through order $t^3$ this is a fact about $A^{(0)},\dots,A^{(3)}$, which we verified for $\delta\le11$. Its extension to order $t^4$ is a conjecture. It gives $\lfloor\delta/2\rfloor$ linear conditions on the $\delta$ values of $M$ at level $\delta$. A second rule is empirical: an insertion in~\eqref{eq:square} with twelve constants, fitted to $A^{(1)},A^{(2)},A^{(3)}$ at $\delta\le4$ and verified on them up to $\delta=11$, predicts the part of the third-order pole proportional to a single $\z_3$ in every sector (End Matter), extending the universality rule of~\cite{A3letter}. Together they leave 29.

The zeros $a_h(t)$ of $Q$ move with $t$. The fourth-order pole defines a second generating function $\mathcal F(t,c)$, which contains $N$ at order $t^3$ (End Matter), and we consider its weighted sums over the zeros,
\begin{equation}\label{eq:traces}
\mathcal Z_p(t)=\sum_{h=1}^{\delta-1}\frac{(\delta\,a_h)^{2p}\,\mathcal F(t,a_h)}{(1-a_h^2)\,[\partial_cQ(t,a_h)]^2}.
\end{equation}
On the known amplitudes the sums are polynomials in the level: $\mathcal Z_0=-\tfrac12(\delta-1)(3\delta+20)-\tfrac54\delta^2(\delta-1)t+O(t^3)$ for $2\le\delta\le27$. At first order in the curvature the weights are known in closed form (End Matter), which explains the values at $t=0$ and the term linear in $\delta$ of every $\mathcal Z_p$. We conjecture, by extrapolation, that the order-$t^3$ terms continue the pattern: $\mathcal Z_0\big|_{t^3}=0$, which is one condition per level on $N+\tfrac34M$; $\mathcal Z_1\big|_{t^3}$ is a polynomial in $\delta$ of degree at most seven; and the linear coefficient of $\mathcal Z_2\big|_{t^3}$ is $\tfrac{19894}{45}$, the value given by the first-order evolution law. We implemented all four conditions independently from the OPE moments alone and confirmed that the solution obeys them~\cite{SM}.

\paragraph*{Integrability input.}
Between these two steps we use eleven numbers (End Matter). Seven are the zeta components of the coefficients of $\bS^2$ and $\bS^3$ in the $\lambda^{-3/2}$ term of the squared dimension on the leading trajectory, with $\bS=\ell+2$, from the strong-coupling expansion of~\cite{Ekhammar:2024rfj}; three are the components of the slope $e_1=\tfrac1{256}(-933+420\z_3+840\z_5)$ of the structure constants at small spin, computed from the asymptotic Bethe ansatz with the first L\"uscher correction~\cite{A3letter}, assuming with~\cite{Basso:2025mca} that the $\lambda^{-2}$ coefficient of the logarithm of the squared structure constant, stripped of a known kinematic factor, is the polynomial $2\sum_{j=1}^5e_j\bS^j$; and the last is one combination of the level-two scalar data, which uses the QSC value of $\tau_6$~\cite{Gromov:2023hzc,A3letter}. With the conditions on the sums~\eqref{eq:traces} imposed through $\delta=12$ they leave three parameters.

\paragraph*{Arithmetic selection.}
The nine zeta components of $e_2,e_3$ are affine in the three remaining parameters. Clearing their least common denominator $D>0$ gives a primitive vector
\begin{equation}\label{eq:lattice}
(D,\,D\,e_2,\,D\,e_3)\in\Lambda\subset\mathbb Z^{10}
\end{equation}
of a rank-four lattice. Inspired by weak-coupling results~\cite{Velizhanin:2010cm}, we assume that the physical vector is the shortest. Lattice reduction~\cite{Lenstra:1982} selects a unique solution, well separated from all alternatives~\cite{SM}.

\section{Results and checks}\label{sec:solution}

The solution is a set of 1398 rational numbers; the largest denominator in our basis is 432. The ancillary files give $W_9$, $R_4$ and the complete insertion $G_4$; $W_3,W_5,W_7$ and $R_1,R_2,R_3$ are given in~\cite{Alday:2026fac}.

\paragraph*{Twist-two structure constants.}
The simple poles on the leading trajectory give $f_8$ for every twist-two operator. For $\bS=2,4,\dots,22$ the results are reproduced by a polynomial of degree five, as assumed, with $e_1$ as supplied and
\begin{align}\label{eq:es}
e_2={}&\tfrac{2945}{512}+\tfrac{215}{128}\z_3-\tfrac{51}{16}\z_3^2-\tfrac{323}{64}\z_5,\nonumber\\
e_3={}&-\tfrac{623}{384}-\tfrac{83}{16}\z_3+\tfrac{27}{16}\z_3^2+\tfrac{571}{128}\z_5-\tfrac{2895}{512}\z_7,\nonumber\\
e_4={}&-\tfrac{139}{64}+\tfrac{1247}{512}\z_3-\tfrac{81}{32}\z_3^2-\tfrac{1513}{512}\z_5-\tfrac{39}{16}\z_3\z_5-\tfrac{1125}{512}\z_7,\nonumber\\
e_5={}&\tfrac{3301}{3072}-\tfrac{363}{1024}\z_3-\tfrac{471}{1024}\z_5-\tfrac{405}{1024}\z_7-\tfrac{595}{3072}\z_9 .
\end{align}
While $e_2$ and $e_3$ depend on the last steps of Table~\ref{tab:stages}, the single-state condition on the leading trajectory already fixes $e_5$ with 45 parameters left. The independent system below gives the same $e_5$ throughout its 88-parameter family. Extending the folded-string calculation of~\cite{Basso:2025mca} by one order confirms this prediction. The $\z_9$ coefficient is $2^{-6}$ times that of $S^5\z_9$ in the regularised value of $W_9$ at $z=0$, continuing the pattern at lower orders.

As at the previous order~\cite{A3letter}, these values can be compared with finite-coupling integrability. The $\lambda^{-2}$ coefficient of the logarithm of the reduced structure constant is $\sum_je_j\bS^j$. For the Konishi operator, $\bS=2$, this is
\begin{equation}\label{eq:konishi}
\tfrac{19}{8}-\tfrac{31}{8}\z_3-\tfrac{159}{4}\z_3^2-\tfrac{639}{16}\z_5-39\z_3\z_5-\tfrac{5955}{64}\z_7-\tfrac{595}{96}\z_9,
\end{equation}
numerically $-249.7771836252$. Finite-coupling data obtained as in~\cite{Ekhammar:2026sli}, with the three lower orders subtracted exactly, give $-249.77718358(5)$. For the spin-four operator the prediction is $-3745.657$ and the data of~\cite{A3letter} give $-3745\pm1$. The agreement tests the amplitude and, independently, the finite-coupling method of~\cite{Ekhammar:2026sli}.

\paragraph*{Low-energy expansion and localisation.}
As in~\cite{A3letter}, we write $A^{(k)}\supset 2\alpha^{(k)}_{a,b}\hat\sigma_2^a\hat\sigma_3^b$, with $\hat\sigma_2\equiv\tfrac12(S^2+T^2+U^2)$ and $\hat\sigma_3\equiv STU$. Expanding our solution gives
\begin{align}
\alpha^{(4)}_{0,0}&=\tfrac{1252363}{384}\z_7,\qquad
\alpha^{(4)}_{1,0}=\tfrac{362938873}{1728}\z_9+\tfrac{837296}{27}\z_3^3,\nonumber\\
\alpha^{(4)}_{0,1}&=\tfrac{10588475}{8}\z_3\z_7+\tfrac{4574215}{8}\z_5^2.\label{eq:alpha4low}
\end{align}
The first two coefficients agree exactly with supersymmetric localisation~\cite{Binder:2019jwn,Chester:2020dja,Alday:2023pet,Alday:2023mvu,A3letter}. Their three rational components are independent on the three-parameter family.

The new coefficient $\alpha^{(4)}_{0,1}$ fixes the cubic term of the Mellin amplitude at order $\lambda^{-5}$. With the higher powers fixed by $A^{(0)},\ldots,A^{(3)}$, the two localisation constraints determine the quadratic and constant terms. This completes the $D^{14}R^4$ correction~\cite{SM} and predicts
\begin{align}
\alpha^{(5)}_{1,0}&=-\tfrac{219167085}{32}\z_3\z_7-\tfrac{24312245}{8}\z_5^2,\nonumber\\
\alpha^{(7)}_{0,0}&=-\tfrac{1067689255}{18}\z_3\z_7-\tfrac{230672350}{9}\z_5^2.
\end{align}

\paragraph*{Level-three spectrum.}
At $(\delta,\ell)=(3,0)$ and $(3,2)$ the solution gives
\begin{equation}
N=-\frac{1110380025}{16384},\qquad N=-\frac{1416474243}{32768},
\end{equation}
and $M=\tfrac{5461013}{512}$ at $(3,0)$. These are the values that follow from the level-three data of~\cite{A3letter}: the QSC shifts $\tau_2,\tau_4$ of the individual states~\cite{Gromov:2023hzc} and their couplings $f_0,f_2$. They were not imposed.

\paragraph*{An independent system.}
As a check we constructed a second system without the one-loop model, the angular conjectures or localisation. It imposes the OPE through level ten, the averages fixed by $A^{(3)}$~\cite{A3letter}, the highest-weight zeta rules, $\tau_8$ and the structure-constant polynomial, the QSC data at levels two and three, the absence of massless poles and the second trajectory. It leaves 88 parameters~\cite{SM}. Our solution satisfies all these conditions. The generalised zeta rules for the $\z_7$ and $\z_3^2$ components of $\avg{f_8}$ give only one independent constraint on the three parameters left before lattice selection~\cite{SM}. Two parameters remain free. We use these rules as checks.

\paragraph*{Structural rules of the remainder.}
The known remainders obey rules that we had found empirically. Write $U^kR_k$ in a Lyndon basis and assign charge $\lfloor|w|/2\rfloor$ to a Lyndon word and $a$ to $\z_{2a+1}$. For $k\le3$ the coefficient of every monomial of charge $c$ is divisible by $U^{\min(c,k)}$; at $U=0$ only a polynomial $p_k$ in $S(L_0-L_1)$ survives; and the leading terms of the sectors of charge one, two and three lie in small spaces built from $W_3,W_5,W_7$~\cite{SM}. None was used; the solution obeys all of them, while generic elements of the ansatz do not.

\paragraph*{Energy-energy correlator.}
We apply the detector transform~\cite{Belitsky:2013ofa,Goncalves:2014ffa,Ren:2026zxs,Jackson:2026eml} to the amplitude selected by~\eqref{eq:lattice} and independently checked by localisation. Following~\cite{A3letter}, we normalise the supergravity contribution to unity and set $\xi=(1-\cos\theta)/2$, where $\theta$ is the angle between the detectors. In the basis of angular functions $Q_{n,2}$ of~\cite{Goncalves:2014ffa}, we find
\begin{equation}\label{eq:EEC4}
\left.\mathrm{EEC}_2\right|_{\lambda^{-3}}
=\sum_{n=0}^4 c_{4,4-n}Q_{n,2}(\xi).
\end{equation}
The highest weight rises from eight to eleven. All weight-eleven terms, including $224\z_{5,3,3}$, occur in $c_{4,4}$ and hence multiply $Q_{0,2}(\xi)$. All five coefficients are given in~\cite{SM}.

\paragraph*{Further data.}
All five new averages for $\delta\le15$ are given in the ancillary files. On the second Regge trajectory the amplitude, combined with QSC data, leads to closed-form conjectures for $\tau_4$ and $f_2$ of all four families~\cite{SM}.

\section{Discussion}\label{sec:discussion}

In the last few weeks $AdS_5 / CFT_4$ saw structure constants at any coupling from QSC and hexagons~\cite{Ekhammar:2026sli},
scattering amplitudes from the pure spinor formalism~\cite{Alday:2026xfe,Alday:2026pij}, string masses from string field theory~\cite{Cho:2026kue}, the third \cite{Alday:2026fac,A3letter} and now the fourth curvature correction to the AdS Virasoro-Shapiro amplitude. We can't help but wonder: Is AdS/CFT about to be solved?

\paragraph*{Note added.}
The day after~\cite{A3letter} was submitted, \cite{Alday:2026fac} appeared, with structural observations complementary to our constraints. Combining the two, together with one-loop data and new structural observations, led to the present Letter.

\begin{acknowledgments}
We thank Luis F. Alday and Ian Moult for discussions on related topics.
A.G. is supported by a Royal Society grant URF$\backslash$R1$\backslash$241371. T.H. is supported by the STFC grant ST/X000591/1. The work of N.G. was supported by the Science and Technology Facilities Council (STFC) under the grant ST/X000753/1. T.H. thanks Hotel Neuwarft in Dagebüll where his part of this work was done for the warm hospitality.
AI tools (GPT Astra~6.2 and~6.3, GPT Sol~6.2, Claude Fable~5.2 and Claude Opus~5.5) were used in preparing this work. Some of the symbolic and numerical verifications were performed in Mathematica through the Wolfbook interface~\cite{Wolfbook}, which records the computations of both the authors and the AI in shared notebooks, so that each step can be inspected. Fast exact symbolic computations were performed with WolfSym~\cite{WolfSym}. The authors take full responsibility for the content of the paper.
\end{acknowledgments}

\section*{End Matter}
\setcounter{equation}{0}
\renewcommand{\theequation}{A\arabic{equation}}
\renewcommand{\theHequation}{A.\arabic{equation}}

\paragraph*{The model.}
The amplitude~\eqref{eq:Ak} is an integral over the position $z$ of one puncture, the other three being at $0$, $1$ and $\infty$. We compute the integrand at a fixed value of $z$ and integrate afterwards. At fixed $z$ the string path integral at large $\lambda$ is dominated by a classical solution. Its action gives the exponential $e^W$ of~\eqref{eq:fact}, and the Gaussian integral over small fluctuations around it gives a prefactor. The prefactor is $B$, the part of the remainder $R$ of highest weight, $B_k=[R_k]_{2k}$ (Sec.~III). As in~\eqref{eq:prefactor}, $B$ is the measure and the vertex operators evaluated on the classical solution, times the determinants of the fluctuations. The four terms of~\eqref{eq:gauss} are the four kinds of fluctuation that we keep, and each is computed order by order in $g$, starting from the flat-space string at $g=0$.

\paragraph*{\csrc{The saddle and the sources.}}
The string lives on the AdS hyperboloid $\mathsf X^2=-R^2$ in flat embedding space. The Lagrange multiplier $V(u)$ in~\eqref{eq:SV} imposes this constraint at every point $u$ of the world-sheet. Its advantage is that the action becomes quadratic in $\mathsf X$, so that at fixed $V$ the string is a free field in a position-dependent potential $V$. The integrals over the string coordinates, over the strengths of the sources and over the reference point can then be done exactly. What is left is a function of $V$ and of two numbers, $\nu$ and $\beta$, which write the contact integral and the Borel transform as ordinary integrals,
\begin{equation}\label{eq:Phi}
\Phi=-\frac{\avg{V,\mathcal GV}}{g}+\beta-\nu+\frac1{g\beta}\sum_e s_e\log(1+g\nu\,t_e).
\end{equation}
Here $K=-\partial\bar\partial$ is the free Laplacian on the world-sheet, $\mathcal G=(K+V)^{-1}$ the propagator of the string in the potential $V$, and $c=1-\mathcal GV$ its profile in the direction normal to AdS. At $V=0$, $\mathcal G=K^{-1}=-\log|u-v|^2$. The sources see the string only at the punctures: $t_e=b_{ij}/(c_ic_j)$ is the propagator $b_{ij}=\mathcal G(z_i,z_j)$ between two finite punctures, rescaled by the profile there, and $s_e=S,U,T$ for the edges $0z$, $01$, $z1$. The classical solution is the stationary point of $\Phi$ in $V$, $\nu$ and $\beta$. At $g=0$ it is the flat-space string at the reference point, with $V=0$, $c=1$ and $\beta=\nu=-SL_0-TL_1$.

The first term of~\eqref{eq:gauss} has two parts. The first is the Gaussian integral over the fluctuations of $V$, $\nu$ and $\beta$ as seen by the sources. Since the sources depend on $V$ only through the three propagators $b_{0z},b_{01},b_{z1}$ and the three values $c_0,c_z,c_1$, it reduces to the determinant of an $8\times8$ matrix $\mathsf H$, the second derivatives of $\Phi$ in these six numbers and in $\beta$, $\tau=\nu/\beta$. The fluctuations of $V$ that the sources do not see are counted with the tangent bosons. The second part is the measure on the saddle, $\mu_*$ in~\eqref{eq:prefactor}: the factors that the exact integrations leave behind, evaluated on the classical solution. In total,
\begin{align}\label{eq:Csc}
C_{\rm sc}={}&\log\tau-2\sum_i\log c_i-\sum_eb_e^{\rm off}\log(1+g\nu t_e)\nonumber\\
&-\tfrac12\log\frac{\det\mathsf H}{\det\mathsf H|_{g=0}} .
\end{align}
The first term is the Jacobian from $\nu,\beta$ to $\tau,\beta$. The second is a factor $c_i^{-2}$ for each source: rescaling the strength of a source of dimension two by the profile $c_i$ at its puncture. The third is what remains of the power of each propagator once the leading part is put into the exponent. The last is the fluctuation determinant, normalised to its flat-space value. Scalar sources would give the powers $b_e^{\rm off}=\tfrac23$. We leave them free, and they are the only free numbers of the model: crossing at first order gives $\tfrac43$ on the edges $0z$ and $z1$, and $B_2$ gives $-\tfrac23$ on the edge $01$.

\paragraph*{\cbos{Tangent bosons.}}
The constraint removes the fluctuation normal to the hyperboloid, which leaves five bosons tangent to AdS$_5$. They fluctuate as in any sigma model on a curved space, expanded around a classical solution. In flat space their operator would be $K$. On the classical string it becomes an operator $\mathcal O$ with two changes: the derivative transports a frame along the string, and a curvature term acts on the directions transverse to the motion. Both are built from the currents of the classical string, which are simple poles at the punctures with the momenta as residues. Their contribution is $-\tfrac12\log\det(\mathcal O K^{-1})$, the determinant normalised to the flat one, which is why $\mathcal O$ appears multiplied by $K^{-1}$. Writing $\mathcal OK^{-1}=1-\sum_jg^jJ_j$ and expanding the logarithm gives traces of products of the $J_j$. Each is a closed loop of propagators, a one-loop diagram of the world-sheet theory. The prime on ${\rm Tr}'$ means that two kinds of loop are dropped. The first is a loop with a single propagator, which starts and ends at the same point; dropping it is the analogue of normal ordering. The second is a loop in which every propagator carries $\bar\partial$. Both are prescriptions that we chose on the lower orders; we have not derived them.

\paragraph*{\crr{Fermionic currents.}}
This is the least derived part of the model. We treat the left and right fermionic currents of the pure-spinor string as free fields with a simple pole between them, and couple the two chiralities through the five-form flux with strength $\sigma$. Integrating them out gives $\tfrac12\log\det(1-\sigma\mathcal K_{\rm RR})$, where the kernel $\mathcal K_{\rm RR}(u,v)$ is the amplitude for a current to go from $v$ to $u$. It has two parts. The first, $K_c$, is the simple pole between two currents, and its powers give closed loops of currents. The second, $V_f$, describes a current that ends on an external state, absorbs that state's momentum and starts again. It is a sum of products $\mathsf l(u)\,\mathsf r(v)$: $\mathsf l(u)$ is a simple pole at each puncture, with a residue built from the momenta, and $\mathsf r(v)$ carries the polarisation of the state and, on the right-moving side, the momentum rotated by the transport along the string, which is how the curvature enters. Because $V_f$ is such a finite sum, the determinant splits into the closed loops and a finite matrix of open chains, each of which starts and ends on an external state. The strength is fixed by requiring that the coupling, which mixes the chiralities, generates the translations of AdS: two translations must close on the AdS rotation, which gives $\sigma^2=-g/32$.

\paragraph*{\cext{External states.}}
In flat space the polarisations give a factor $U^2$, one $U$ from each chirality. On the saddle the two chiralities see different invariants, the residues of $\partial_z\Phi_*$ and $\partial_{\bar z}\Phi_*$. In terms of the words of $W$ they are obtained by removing the first letter, $\mathsf d_{a,L}$, or its conjugate, $\mathsf d_{a,R}$,
\begin{equation}\label{eq:frames}
S_j=S-\mathsf d_{0,j}W,\quad T_j=T-\mathsf d_{1,j}W,\quad U_j=-S_j-T_j.
\end{equation}
We assume that each chirality keeps the flat-space factor with its own invariants, so that $U^2$ becomes $U_LU_R$. The two spinor frames are also rotated relative to each other, by the difference of the angles $\cos^2\theta_j=-S_j/U_j$. Their overlap, for Gaussian spinor states, gives the second term of
\begin{equation}
H_{\rm ext}=\log\frac{U_LU_R}{U^2}+4\log\frac{1+\cos(\theta_L-\theta_R)}{2}.
\end{equation}

\paragraph*{Prescriptions.}
We compute the tangent and current terms at fixed $S_L,U_L$ and then re-expand at fixed $S,T$ with~\eqref{eq:frames}. All integrals are finite parts at the punctures and at infinity, and the logarithm of the cutoff at coincident points has zero finite part. The finite parts at $z=1$ need the values there of single-valued polylogarithms. A word that starts with the letter $1$ diverges at $z=1$, so its value there is a regularisation choice. We take $\cL_{11111010}(1)=-12\z_3\z_5$. Besides the three offsets and $\sigma^2$, the model assumes that the four terms are complete, with no ghost, contact or vertex term at weight $2k$, that the external states keep their flat-space polarisation tensor in the local frames, that the current kernel is a simple pole, and the two omissions in ${\rm Tr}'$.

\paragraph*{OPE data.}
For a state $a$ at level $\delta$ let $\epsilon=g/\delta$ and
\begin{align}
\Delta_a+2&=\epsilon^{-1/2}\big(2+\epsilon X_a+\epsilon^2Y_a+\epsilon^3Z_a+\dots\big),\nonumber\\
f^a&=f_0^a+\epsilon F_2^a+\epsilon^2F_4^a+\dots,
\end{align}
so $X=\sqrt\delta\,\tau_2$, $Y=\delta^{3/2}\tau_4$, $Z=\delta^{5/2}\tau_6$ and $F_{2i}=\delta^if_{2i}$. Then $M=\sum_af_0^aX_a^4$ and $N=\big[\sum_a(F_2^aX_a^3+3f_0^aX_a^2Y_a)\big]_0$, where $[F]_0$ denotes the rational part of $F$ and $F\big|_{\z_3}$ the coefficient of $\z_3$. We write $x_a=X_a+\sigma_\ell$ and $\Pi(t,c)$ for the left side of~\eqref{eq:square}.

\paragraph*{Angular generating functions.}
The sums~\eqref{eq:traces} need a generating function for the fourth-order pole. We take the one for which the sums are polynomial in $\delta$ on $A^{(1)},A^{(2)},A^{(3)}$,
{\small\medmuskip=1mu \thickmuskip=2mu
\begin{equation}
\mathcal F=\sum_{\ell,a}q_\ell e^{tx_a}\Big[F_2^a-\tfrac{39}{4}(\ell+1)f_0^a+t f_0^a\big(Y_a+\tfrac14X_a^2\big)\Big]_0,
\end{equation}}
which fixes the constants $\tfrac{39}{4}$ and $\tfrac14$. The conditions on $A^{(4)}$ follow from how the sums depend on the new data. At fixed lower orders the order-$t^3$ term of $\mathcal Z_p$ varies as
\begin{align}
\frac16\sum_{h=1}^{\delta-1}&(\delta-2h)^{2p}\binom{\delta-1}{h}\binom{\delta-1}{h-1}\nonumber\\
&\times\sum_\ell q_\ell\big(1-\tfrac{2h}{\delta}\big)\,\Delta\big(N+\tfrac34M\big),
\end{align}
where $\Delta$ denotes the variation, so the sums relate the fourth- and fifth-order poles. At first order in the curvature, and assuming a form of the exchange kernel that we checked for spins up to 64, the weight of the zero $h$ is $-10-3(h\Lambda_h+m\Lambda_m)$ with $m=\delta-h$ and $\Lambda_i=H_\delta-H_i$ a difference of harmonic numbers, which gives the linear coefficient $-\tfrac{6p+17}{2}\,2^{2p}B_{2p}$ of $\mathcal Z_p(0)$; the evolution law assumes that this coefficient is multiplied by $e^{p(2p+3)t/2}$. With the lower amplitudes, $\mathcal Z_1\big|_{t^3}=-\tfrac{5}{15552}\delta(\delta-1)(\delta-2)(772\delta^3+21681\delta^2-54405\delta+31050)$ on the solution, of degree six where seven was allowed. The solve uses $\delta\le12$; the degree and linear-coefficient properties of all sums with $p\le12$ were then checked through $\delta=33$.

\paragraph*{Single-$\z_3$ rule.}
This rule is empirical: the part of the residues proportional to a single $\z_3$ is determined by the leading moments, through an insertion in~\eqref{eq:square} whose constants are fitted on the lower amplitudes. With $\mathsf C=(c^2-1)\partial_c^2+3c\,\partial_c$, for which $\mathsf Cq_\ell=\ell(\ell+2)q_\ell$, let
\begin{align}
\mathcal V={}&\sum_{\ell,a}q_\ell\,e^{tx_a}\Big(\delta^{-3}\big[F_4^a+tF_2^aY_a+f_0^a(tZ_a+\tfrac{t^2}{2}Y_a^2)\big]\big|_{\z_3}\nonumber\\
&-(2-3t)\big[F_2^a+tf_0^aY_a\big]_0\Big).
\end{align}
The rule is
\begin{align}\label{eq:zeta3rule}
\mathcal V={}&(-2+\tfrac92t)\,\partial_t\Pi+(-9+\tfrac32t)\,\Pi\nonumber\\
&+(2-\tfrac38t)\,\mathsf C\Pi-6\,Q\,\mathsf CQ .
\end{align}
Its orders $t^0$ and $t^1$ concern $A^{(2)}$ and $A^{(3)}$. The order $t^2$ gives the single-$\z_3$ part of the third-order pole of $A^{(4)}$.

\paragraph*{Integrability input.}
Let $\mathcal E_4(\bS)$ be the $\lambda^{-3/2}$ coefficient of $(\Delta+2)^2$ on the leading trajectory. The slope function~\cite{Basso:2011rs} gives its linear coefficient $\tfrac{135}{64}$. The strong-coupling expansion of~\cite{Ekhammar:2024rfj} gives the coefficients of $\bS^2$ and $\bS^3$,
\begin{equation}
-\tfrac{111}{16}+\tfrac38\z_3+\tfrac{15}{2}\z_5,\qquad \tfrac{547}{128}+21\z_3-9\z_3^2-\tfrac{15}{4}\z_5 .
\end{equation}
At $(\delta,\ell)=(2,0)$ the state with $X=2$ first couples at this order, with $f_4=\tfrac5{16}$, which uses the QSC value of $\tau_6$ for the state with $X=8$~\cite{Gromov:2023hzc,A3letter}. With $d=\epsilon X+\epsilon^2Y+\dots$, this gives
\begin{equation}
\avg{f(d-8\epsilon)^2}\big|_{\epsilon^4}-\frac{\big(\avg{f(d-8\epsilon)}\big|_{\epsilon^2}\big)^2}{\avg{f_0}}=4\cdot\tfrac5{16}\cdot6^2=45.
\end{equation}

\paragraph*{Second trajectory.}
On $\ell=2\delta-4$ four distinct dimensions occur for $\delta\ge4$: two single states $A,B$ and two parity pairs $\pm$. With $\mathsf D=64\delta^2-120\delta+225$, the conjectured shifts are $X_{A,B}=\tfrac12(3\delta^2\pm3\delta-2)$ and $X_\pm=\tfrac1{12}(18\delta^2-10\delta+3\pm\sqrt{\mathsf D})$~\cite{A3letter,Julius:2024ewf}. With them, the four moments fixed through $A^{(3)}$ give the weights per state,
\begin{align}
f_0^A&=\delta\,r,\qquad f_0^B=0,\nonumber\\
f_0^\pm&=\frac{(\delta-2)r}{6}\Big(\delta+2\pm\frac{8\delta^2+\delta+30}{\sqrt{\mathsf D}}\Big),
\end{align}
$r=4^{2-2\delta}\delta^{2\delta-3}(2\delta-3)/\Gamma(\delta)^2$, and hence $M=\sum_af_0^aX_a^4$. These reproduce the moments $\sum f_0X^j$, $j\le4$, of the solution for $\delta=3,\dots,11$; for $j=4$ and $\delta\ge7$ this is a test.

\clearpage
\onecolumngrid
\begin{center}
{\large\bfseries Supplemental Material}
\end{center}
\setcounter{section}{0}
\setcounter{equation}{0}
\setcounter{table}{0}
\setcounter{figure}{0}
\setcounter{secnumdepth}{2}
\renewcommand{\thesection}{S\arabic{section}}
\renewcommand{\thesubsection}{\thesection.\arabic{subsection}}
\renewcommand{\theequation}{S\arabic{equation}}
\renewcommand{\thetable}{S\arabic{table}}
\renewcommand{\theHequation}{S.\arabic{equation}}
\renewcommand{\theHtable}{S.\arabic{table}}
\makeatletter
\renewcommand{\p@subsection}{}
\makeatother
\section{Counting and lattice selection}\label{sm:closing}

\subsection{Counting}\label{sm:counting}
Starting from the 38 parameters of Table~\ref{tab:stages} and imposing the conditions in order, the number of free parameters is: square at order $t^4$ 33, single-$\z_3$ rule 29, the coefficients of $\bS^2$ and $\bS^3$ in $\mathcal E_4$ 22, $e_1$ 19, the level-two combination 18, $\mathcal Z_0\big|_{t^3}=0$ for $\delta\le10$ 10, the degree bound on $\mathcal Z_1\big|_{t^3}$ and the linear coefficient of $\mathcal Z_2\big|_{t^3}$ 7, and then $\mathcal Z_0$ and $\mathcal Z_1$ at $\delta=11$ and at $\delta=12$, $7\to6\to5\to4\to3$. The family therefore has dimension 7, 5 and 3 with the conditions imposed through $\delta=10$, 11 and 12. All ranks were computed modulo 18 primes near $2^{25}$, with identical results. At $\delta\le12$ the three rational numbers in $\alpha^{(4)}_{0,0}$ and $\alpha^{(4)}_{1,0}$ are independent functions of the three parameters, so their reproduction by the lattice selection is a test. Adding the three level-three QSC rows of the Letter gives dimensions 6, 4 and 2. Propagating variations along the three remaining directions to levels $13\le\delta\le27$, we found at two primes that the angular conditions add no rank.

\subsection{Lattice selection}\label{sm:lattice}
Order the zeta components as $e_2=([e_2]_0,e_2|_{\z_3},e_2|_{\z_5},e_2|_{\z_3^2})$ and $e_3=([e_3]_0,e_3|_{\z_3},e_3|_{\z_5},e_3|_{\z_3^2},e_3|_{\z_7})$. On a family of dimension $f$ these nine numbers are affine functions of the parameters, and their linear part has rank $f$ at the primes tested. Adding a homogenising coordinate gives a subspace $\mathsf E\subset\mathbb Q^{10}$ of dimension $f+1$, and $\Lambda=\mathsf E\cap\mathbb Z^{10}$.

\paragraph*{Construction.} The family is known modulo primes; we did not reconstruct a basis over $\mathbb Q$. With $\mathsf E_p$ the image of the homogenised family over $\mathbb F_p$ and $\Pi_K=p_1\cdots p_K$, let
\begin{equation}
\Lambda_K=\{x\in\mathbb Z^{10}:\ x\bmod p_i\in\mathsf E_{p_i}\ \text{for all }i\le K\}.
\end{equation}
Every vector of $\Lambda$ lies in $\Lambda_K$ if the reductions are faithful. We reduce $\Lambda_K$ with LLL~\cite{Lenstra:1982}, using eight primes near $2^{25}$, so that $\Pi_K\approx2^{200}$.

\paragraph*{Result.} At all three cutoffs of Table~\ref{tab:lattice} the shortest vector of $\Lambda_K$, with $D>0$, is
\begin{equation}\label{eq:shortest}
(1536;\ 8835,\,2580,\,-7752,\,-4896;\ -2492,\,-7968,\,6852,\,2592,\,-8685),
\end{equation}
of length $1.923\times10^4$. Dividing by $D=1536$ gives $e_2$ and $e_3$ of Eq.~\eqref{eq:es}. In an LLL-reduced basis $b_1,b_2,\dots$ with Gram--Schmidt vectors $b_j^*$, every vector not proportional to $b_1$ is at least as long as $\min_{j>1}\|b_j^*\|$, the last column of Table~\ref{tab:lattice}, computed from exact Gram determinants. The first $f+1$ reduced vectors also satisfy the image conditions at ten primes not used in the reduction. At cutoff $\delta=12$ the ratio of the bound to the length of~\eqref{eq:shortest} exceeds $68^2$, so rescaling each coordinate by an independent factor between $1/68$ and $68$ leaves the selection unchanged. The criterion was formulated after the solution was known.

\begin{table}[h]
\caption{Lattice selection with eight primes. The last two columns give the length of the shortest vector of $\Lambda_K$ and a lower bound on the length of every vector of $\Lambda_K$ not proportional to it.}\label{tab:lattice}
\begin{tabular}{ccccc}
\hline\hline
Conditions through & $f$ & $\dim\mathsf E$ & shortest & lower bound\\
\hline
$\delta=10$ & 7 & 8 & $1.923\times10^4$ & $10\,686\,045$\\
$\delta=11$ & 5 & 6 & $1.923\times10^4$ & $90\,256\,106$\\
$\delta=12$ & 3 & 4 & $1.923\times10^4$ & $90\,256\,106$\\
\hline\hline
\end{tabular}
\end{table}

\section{Checks}\label{sm:checks}

\subsection{The independent system}\label{sm:indep}
With $F_i=f_i\delta^{i/2}$, $T_i=\tau_i\delta^{(i-1)/2}$ and $y=\lambda^{-1/4}$, the independent system assumes that the zeta values of highest weight in the OPE data of every state at level $\delta$ are generated by
\begin{equation}
\textstyle\sum_iF_iy^i\supset F_0\exp\!\big(2\z_3\delta^3y^2-3\z_5\delta^5y^4+\tfrac{45}{8}\z_7\delta^7y^6\big),\qquad
\textstyle\sum_iT_{2i}y^{2i-2}\supset T_2-3\z_3\delta^3y^2+\tfrac{15}{2}\z_5\delta^5y^4+u\,y^6,
\end{equation}
with $u=u_7\z_7\delta^7+u_{35}\z_3\z_5\delta^8+(u_{333}\z_3^3+u_9\z_9)\delta^9$. The exponents in the first relation are the values of $W_3,W_5,W_7$ at $z=0$. At total order three these rules reproduce those of~\cite{A3letter}. The system gives $u_{35}=u_{333}=u_9=0$ before any input on $\tau_8$ and, with $\tau_8$ from~\cite{Ekhammar:2024rfj}, $u_7=-\tfrac{315}{16}$. Its parameter count is $230\to181$ (OPE form, $\delta\le8$) $\to120$ (leading trajectory, $A^{(3)}$ data, zeta rules) $\to104$ ($\tau_8$) $\to100$ ($e_1$) $\to92$ (QSC) $\to91$ (no massless poles) $\to88$ (second trajectory). The high-energy rule of~\cite{Alday:2023pzu,A3letter} and the leading-weight relation of~\cite{Alday:2026pij} hold identically in the factorised representation. Inserting the solution fixes all OPE averages through level ten.

\subsection{Structural rules}\label{sm:structural}
Let $Y_w$ denote the Lyndon-basis functions and $q=S(L_0-L_1)$. At $U=0$, $U^kR_k=p_k(q)$ with $p_1=-3+\tfrac{10}{3}q-\tfrac12q^2$ and $p_2,p_3$ of degrees four and six. The leading term of the charge-one sector is $\Phi_1\,S^2P^{(1)}_k(q)$ with $\Phi_1=4\z_3+(Y_0+Y_1)Y_{01}-2Y_{001}-2Y_{011}$, twice the charge-one part of $W_3/S^2$ at $U=0$. The charge-two and charge-three sectors lie in the spans of products of $\Phi_1$, $Y_{01}$, $Y_{01}(Y_{0001}-Y_{0111})$ and the charge-two and charge-three parts of $W_5$ and $W_7$ at $U=0$, times powers of $q$. Imposing localisation on the 88-parameter system leaves 85 parameters, of which 68 survive these rules. The rules hold on the solution, while the sum of the solution and any of six random elements of the ansatz violates them. On the solution,
\begin{equation}
p_4=\tfrac{23}{8}-\tfrac{50171}{216}q+\tfrac{9029}{8}q^2-\tfrac{205967}{144}q^3+\tfrac{3697787}{5184}q^4-\tfrac{71245}{432}q^5+\tfrac{895}{48}q^6-\tfrac{95}{96}q^7+\tfrac{5}{256}q^8,
\end{equation}
whose leading coefficient continues the pattern $(-1)^k(k+1)/4^k$.

\subsection{Generalised zeta rules}\label{sm:zetacheck}
Let $\mathcal S_i(c)=\sum_\ell q_\ell(c)\,\delta^i\avg{f_{2i}}_{\delta,\ell}$, $\mathcal H=Q\,\mathsf CQ$, $\mathcal H_r=\partial_t^r\mathcal H|_{t=0}$, and let $\Pi_r$, $Q_r$ be the coefficients of $t^r/r!$ in $\Pi$ and $Q$. The rule~\eqref{eq:zeta3rule} at $t=0$ is the first of a sequence. With $A_j=2,-3,\tfrac{45}{8}$,
\begin{equation}
\frac{\mathcal S_{j+1}\big|_{\z_{2j+1}}}{\delta^{2j+1}}-A_j\,[\mathcal S_1]_0
=b_j\Pi_0+jA_j\Big(-\Pi_1+\frac{j+1}{2}\mathsf C\Pi_0-(2j+1)\mathcal H_0\Big),
\qquad (b_1,b_2,b_3)=(-9,\,36,\,-\tfrac{6675}{32}),
\end{equation}
and for the $\z_3^2$ component
\begin{align}
\frac{\mathcal S_4\big|_{\z_3^2}}{\delta^6}-2\frac{\mathcal S_3\big|_{\z_3}}{\delta^3}+2[\mathcal S_2]_0
={}&2\Pi_2-4\mathsf C\Pi_1+2\mathsf C^2\Pi_0+12\mathcal H_1-12\mathsf C\mathcal H_0\nonumber\\
&+9\big((\mathsf CQ_0)^2+Q_0\mathsf C^2Q_0\big)+12[\mathcal S_1]_0-48\Pi_0-18\Pi_1-9\mathcal H_0 .
\end{align}
The coefficients of the two fourth-order identities ($j=3$ and $\z_3^2$) were fitted to the solution at $\delta\le5$. They then hold over the rationals at levels 6 to 12 and modulo two primes at levels 13 to 15. As conditions on $R_4$ they fix one combination of the three parameters left before the lattice selection, because the coefficients of $\Pi_0$ are not known in advance.

\section{Second Regge trajectory}\label{sm:regge2}

We use the notation of the End Matter, with $\delta^{3/2}\tau_4=R-3\delta^3\z_3$, which assumes the universal $\z_3$ term on every state. The families are labelled by their low-lying members: $A$ (states 4 and 197 at $\delta=2,3$), $B$ (states 3 and 196), and the parity pairs $+$ (states 198 and 199 at $\delta=3$) and $-$ (absent below $\delta=4$).

\paragraph*{Proposal.} For the next shifts we propose
\begin{align}
R_A&=\tfrac1{16}(-21\delta^4-92\delta^3+113\delta^2+12\delta-4),\qquad
R_B=R_A+\tfrac12\delta(15\delta^2-15\delta+12),\qquad R_\pm=p\pm q/\sqrt{\mathsf D},\nonumber\\
864\,p&=-1134\delta^4+632\delta^3+1800\delta^2+2565\delta-351,\qquad
864\,q=-7040\delta^4+16896\delta^3-25326\delta^2-22545\delta-2025.
\end{align}
At $\delta=2,3$ they give the QSC values $R_A=-\tfrac{75}{2},-196$ and $R_+=-82$ of~\cite{A3letter} and predict $R_B=\tfrac92,-43$.

\paragraph*{The constraint from the amplitude.} The amplitudes fix $N_j=\big[\sum_i(F_2^iX_i^j+jf_0^iX_i^{j-1}Y_i)\big]_0$, $j=0,\dots,3$, of which $N_3=N$ is new. For a cubic $\chi$, $\sum_j\chi_jN_j=\big[\sum_i(F_2^i\chi(X_i)+f_0^iY_i\chi'(X_i))\big]_0$. Choosing $\chi(x)=(x-X_A)(x-X_+)(x-X_-)$ removes the unknown $F_2$ of $A$ and of the pair. Assuming $f_2^B=0$,
\begin{equation}\label{eq:constraint}
27\delta^2R_A-(\delta-2)\big[(8\delta^2+3\delta+45)\,p+(\delta+3)\,q\big]=\varkappa(\delta),
\end{equation}
with
\begin{equation}
432\,\varkappa=4536\delta^7-21688\delta^6-52975\delta^5+3558\delta^4+94788\delta^3-37908\delta^2+55647\delta-21870 ,
\end{equation}
which the proposal satisfies identically. The constraint is invariant under $(p,q)\to(p+(\delta+3)H,\ q-(8\delta^2+3\delta+45)H)$ with $H$ a quadratic in $\delta$, so the amplitude alone does not determine $\tau_4$. We interpolated $R_A$ and $R_B$ from low levels with assumed degrees and selected $H$ by QSC fits at $\delta=4,5,6$ together with $p(0)=-\tfrac{13}{32}$, $q(0)=-\tfrac{75}{32}$. Without these two conditions most variants of the fit prefer a nearby alternative, for example $H=(\delta^2-10\delta+24)/864$. This ambiguity is open.

\paragraph*{Comparison with the QSC.} Table~\ref{tab:regge2} compares the proposal with fits of QSC dimensions up to $\mathsf g=10$, where $\lambda=(4\pi\mathsf g)^2$, using rational extrapolation in $1/\mathsf g$ and the median over fit windows and degrees. The spreads are not statistical errors. The fitted $\tau_2$ lies below the proposed value in every case, by $10^{-8}$ to $4\times10^{-4}$, and several proposed $\tau_4$ lie outside the range of the fits, most clearly for $A$ at spin ten, which was not used in the search. Inserting the fitted slopes into~\eqref{eq:constraint} gives the rational part of the fourth-order pole as $-99234.279$, $-52788.466$, $27430.269$ and $-340808.317$ at spins 4, 6, 8 and 10, against $-99234.354$, $-52788.574$, $27430.166$ and $-340809.317$ from the amplitude.

\begin{table}[h]
\caption{Second trajectory. $\Delta\tau_2$ is the deviation of the freely fitted $\tau_2$ from the proposal. The fitted $\tau_4$ is obtained with $\tau_2$ fixed. The proposed value is $\tau_4=\delta^{-3/2}(R-3\delta^3\z_3)$ with $\delta=\ell/2+2$.}\label{tab:regge2}
\begin{ruledtabular}
\begin{tabular}{rcrrcrr}
$\ell$ & family & $\Delta\tau_2$ (fit) & $\tau_4$ (fit) & $R$ (proposed) & $\tau_4$ (proposed) & difference\\
\hline
2 & $B$ & $-3.3\times10^{-6}$ & $-27.013367$ & $-43$ & $-27.013567$ & $2.0\times10^{-4}$\\
2 & $A$ & $-4.1\times10^{-6}$ & $-56.458133$ & $-196$ & $-56.458430$ & $3.0\times10^{-4}$\\
2 & $+$ & $-4.0\times10^{-8}$ & $-34.519115$ & $-82$ & $-34.519120$ & $5.0\times10^{-6}$\\
4 & $B$ & $-2.0\times10^{-6}$ & $-54.380561$ & $-\tfrac{817}{4}$ & $-54.380616$ & $5.5\times10^{-5}$\\
4 & $A$ & $-2.2\times10^{-5}$ & $-102.378210$ & $-\tfrac{2353}{4}$ & $-102.380616$ & $2.4\times10^{-3}$\\
4 & $+$ & $-4.7\times10^{-6}$ & $-65.753302$ & $-\tfrac{211147}{864}-\tfrac{1218317}{864\sqrt{769}}$ & $-65.753393$ & $9.1\times10^{-5}$\\
4 & $-$ & $-6.4\times10^{-5}$ & $-53.040929$ & $-\tfrac{211147}{864}+\tfrac{1218317}{864\sqrt{769}}$ & $-53.041114$ & $1.9\times10^{-4}$\\
6 & $B$ & $-1.6\times10^{-5}$ & $-92.103908$ & $-579$ & $-92.105549$ & $1.6\times10^{-3}$\\
6 & $A$ & $-9.6\times10^{-5}$ & $-161.867524$ & $-1359$ & $-161.870869$ & $3.3\times10^{-3}$\\
6 & $+$ & $-6.5\times10^{-6}$ & $-108.540284$ & $-\tfrac{3051}{4}$ & $-108.540648$ & $3.6\times10^{-4}$\\
6 & $-$ & $-8.6\times10^{-5}$ & $-90.582561$ & $-\tfrac{15173}{27}$ & $-90.581710$ & $-8.5\times10^{-4}$\\
8 & $B$ & $-8.2\times10^{-6}$ & $-141.350462$ & $-\tfrac{2597}{2}$ & $-141.351403$ & $9.4\times10^{-4}$\\
8 & $A$ & $-4.6\times10^{-5}$ & $-235.653606$ & $-\tfrac{5369}{2}$ & $-235.656758$ & $3.2\times10^{-3}$\\
8 & $+$ & $-1.1\times10^{-5}$ & $-163.777231$ & $-\tfrac{46419}{32}-\tfrac{80535}{32\sqrt{201}}$ & $-163.778482$ & $1.3\times10^{-3}$\\
8 & $-$ & $-1.0\times10^{-5}$ & $-139.620986$ & $-\tfrac{46419}{32}+\tfrac{80535}{32\sqrt{201}}$ & $-139.621662$ & $6.8\times10^{-4}$\\
10 & $B$ & $-2.2\times10^{-5}$ & $-203.148662$ & $-\tfrac{5051}{2}$ & $-203.151399$ & $2.7\times10^{-3}$\\
10 & $A$ & $-2.1\times10^{-4}$ & $-324.463321$ & $-\tfrac{9545}{2}$ & $-324.477994$ & $1.5\times10^{-2}$\\
10 & $+$ & $-3.7\times10^{-4}$ & $-232.349221$ & $-\tfrac{1200077}{432}-\tfrac{6254263}{432\sqrt{2521}}$ & $-232.351677$ & $2.5\times10^{-3}$\\
10 & $-$ & $-3.5\times10^{-4}$ & $-201.211757$ & $-\tfrac{1200077}{432}+\tfrac{6254263}{432\sqrt{2521}}$ & $-201.213807$ & $2.1\times10^{-3}$\\
\end{tabular}
\end{ruledtabular}
\end{table}

\paragraph*{Subleading weights.} Inverting the same Vandermonde system for $F_2$, with $f_2\big|_{\z_3}=2\delta^2f_0$ on every state, gives
\begin{equation}
f_2^A=f_0^A\Big[2\delta^2\z_3-\frac{112\delta^3-1296\delta^2+3608\delta-1767}{96\,\delta}\Big],\qquad f_2^B=0,\qquad
f_2^\pm=f_0^\pm\Big[2\delta^2\z_3-\frac{P_5}{288\,\delta\,\mathsf D}\mp\frac{Q_3}{72\,\delta\sqrt{\mathsf D}}\Big],
\end{equation}
with $P_5=21504\delta^5-368512\delta^4+1413840\delta^3-2730888\delta^2+2862540\delta-876825$ and $Q_3=976\delta^3-5166\delta^2+10485\delta-6075$. At $\delta=3$ they give $\delta f_2=-\tfrac{33777}{32768}$ for $A$ and $\tfrac{97875}{16384}$ for the pair, as in~\cite{A3letter}. The value $f_2^B=0$ is an assumption, which the inversion returns but does not test.

\section{Low-energy expansion and Mellin amplitude}\label{sm:low4}

Expanding~\eqref{eq:Ak} through degree five gives, beyond~\eqref{eq:alpha4low},
\begin{equation}
\alpha^{(4)}_{2,0}=\tfrac{4354243333}{1152}\z_{11}+\tfrac{39866326}{27}\z_3^2\z_5+3850\z^{\rm sv}_{5,3,3},\qquad
\alpha^{(4)}_{1,1}=\tfrac{12100314685}{432}\z_3\z_9+\tfrac{764218711}{32}\z_5\z_7+\tfrac{26728147}{27}\z_3^4.
\end{equation}
We use the single-valued zeta values and the shifted Mellin variables of~\cite{A3letter}, with $s_1+s_2+s_3=0$, $\sigma_2\equiv s_1^2+s_2^2+s_3^2$ and $\sigma_3\equiv s_1s_2s_3$. The Borel transform relates the coefficient $M_5\equiv M\big|_{\lambda^{-5}}$ of the Mellin amplitude to the Wilson coefficients,
\begin{equation}\label{eq:M5def}
M_5=\sum_{2a+3b\le7}\frac{\Gamma(2a+3b+6)}{8^{a+b}}\,\alpha^{(7-2a-3b)}_{a,b}\,\sigma_2^a\sigma_3^b .
\end{equation}
The coefficient of $\sigma_3$ is $5040\,\alpha^{(4)}_{0,1}$. The two terms not fixed by $A^{(0)},\dots,A^{(4)}$, $\alpha^{(5)}_{1,0}\sigma_2$ and $\alpha^{(7)}_{0,0}$, follow from the two integrated correlators~\cite{Binder:2019jwn,Chester:2020dja,Alday:2023pet},
\begin{equation}
I_2[M_5]=0,\qquad I_4[M_5]=-42525\,\z_3\z_7-27540\,\z_5^2,
\end{equation}
in the normalisation $I_2[1]=-\tfrac1{40}$, $I_4[1]=\tfrac{16}5$. The value of $I_4$ is four times the sum of the terms with $m+n=6$ in Eq.~(A.4) of~\cite{Alday:2023pet}. The functionals on the other monomials follow from the kernels of~\cite{Caron-Huot:2024tzr} and Barnes' first lemma, for example $I_2[\sigma_2^2\sigma_3]=-\tfrac{102656}{93555}$ and $I_4[\sigma_2^2\sigma_3]=\tfrac{3774464}{18711}$. Solving the two linear equations gives $\alpha^{(5)}_{1,0}$ and $\alpha^{(7)}_{0,0}$ of the Letter, and
\begin{align}
M_5={}&\z_3\z_7\Big(1871100\sigma_2^2\sigma_3-4209975\sigma_2^3-\tfrac{117411525}{2}\sigma_3^2+\tfrac{2874477375}{8}\sigma_2\sigma_3\nonumber\\
&\qquad-\tfrac{5577325425}{16}\sigma_2^2+6670739250\sigma_3-\tfrac{69037631775}{16}\sigma_2-\tfrac{21353785100}{3}\Big)\nonumber\\
&+\z_5^2\Big(935550\sigma_2^2\sigma_3-\tfrac{4521825}{2}\sigma_2^3-17775450\sigma_3^2+\tfrac{321701625}{2}\sigma_2\sigma_3\nonumber\\
&\qquad-\tfrac{648164475}{4}\sigma_2^2+2881755450\sigma_3-\tfrac{7658357175}{4}\sigma_2-\tfrac{9226894000}{3}\Big).
\end{align}

\section{Energy-energy correlator}\label{sm:eec}
We use the angular functions $Q_{n,2}$ of~\cite{Goncalves:2014ffa} as in~\cite{A3letter} and, following~\cite{Jackson:2026eml}, sum the residues of $A^{(k)}$ for $0\le k\le4$ by analytic continuation; the regulator poles cancel at each order. The coefficients in~\eqref{eq:EEC4} are
{\allowdisplaybreaks
\begin{align}
c_{4,0}={}&5040\z_3^2+\tfrac{86625}{2}\z_6,\nonumber\\
c_{4,1}={}&-5040\z_2+10080\z_3-10710\z_4+6300\z_5+5040\z_2\z_3-510510\z_6-64260\z_3^2,\nonumber\\
c_{4,2}={}&\tfrac{128260}{3}\z_2-\tfrac{256460}{3}\z_3+91190\z_4-\tfrac{127600}{3}\z_5-44950\z_2\z_3+322420\z_3^2+\tfrac{7278070}{3}\z_6-4725\z_7-960\z_2\z_5+4890\z_3\z_4,\nonumber\\
c_{4,3}={}&-\tfrac{5964323}{45}\z_2+\tfrac{2341499}{9}\z_3-\tfrac{1617341}{6}\z_4+\tfrac{979669}{9}\z_5+\tfrac{2052431}{15}\z_2\z_3-749022\z_3^2-\tfrac{391081285}{72}\z_6+18465\z_7\nonumber\\
&+8120\z_2\z_5-24730\z_3\z_4-\tfrac{784}{15}\z_{5,3}-\tfrac{2716}{45}\z_8+112\z_3\z_5-\tfrac{168}{5}\z_2\z_3^2-\tfrac{31130}{9}\z_9-\tfrac{664}{3}\z_3^3\nonumber\\
&+900\z_3\z_6-631\z_2\z_7+3380\z_4\z_5,\nonumber\\
c_{4,4}={}&\tfrac{303550537}{2100}\z_2-\tfrac{116532139}{420}\z_3+\tfrac{78082853}{280}\z_4-\tfrac{22508833}{210}\z_5-\tfrac{49802217}{350}\z_2\z_3+\tfrac{23667078}{35}\z_3^2+\tfrac{1603706471}{336}\z_6\nonumber\\
&-17748\z_7+33895\z_3\z_4-15810\z_2\z_5+\tfrac{372}{25}\z_{5,3}+\tfrac{3007}{175}\z_8-\tfrac{1116}{35}\z_3\z_5+\tfrac{1674}{175}\z_2\z_3^2+13078\z_9\nonumber\\
&+\tfrac{13528}{15}\z_3^3-3642\z_3\z_6-14068\z_4\z_5+\tfrac{16876}{5}\z_2\z_7+224\z_{5,3,3}-\tfrac{164232}{7}\z_{11}+96\z_3\z_{5,3}+8600\z_2\z_9\nonumber\\
&+7512\z_4\z_7+\tfrac{776}{7}\z_3\z_8+\tfrac{7020}{7}\z_5\z_6+\tfrac{144}{7}\z_2\z_3^3-\tfrac{720}{7}\z_3^2\z_5.
\end{align}}
Here $\z_{5,3}$ and $\z_{5,3,3}\equiv\sum_{i>j>k\ge1}i^{-5}j^{-3}k^{-3}$ are nested sums with the larger index first. The projections of~\eqref{eq:EEC4} onto $P_0$ and $P_1$ vanish.

\section{Ancillary files}\label{sm:anc}

\paragraph*{\texttt{AdSVS4.wl}.} A Mathematica package without external dependencies, in the conventions of the ancillary file \texttt{AdSVS.wl} of~\cite{Alday:2026fac}, which contains $W_3,W_5,W_7$ and $R_1,R_2,R_3$. It defines $W_9$, $B_4$, $R_4$ (including the factor $U^{-4}$), the complete insertion $G_4$ obtained by expanding~\eqref{eq:fact}, and the integrand of~\eqref{eq:Ak}, as functions of $S$, $T$ and $z$.

\paragraph*{\texttt{A4\_OPE\_averages.wl}.} The five new averages $\avg{f_0\tau_2^4}$, $\avg{f_2\tau_2^3+3f_0\tau_2^2\tau_4}$, $\avg{f_4\tau_2^2+2f_2\tau_2\tau_4+f_0(\tau_4^2+2\tau_2\tau_6)}$, $\avg{f_6\tau_2+f_4\tau_4+f_2\tau_6+f_0\tau_8}$ and $\avg{f_8}$ for all $(\delta,\ell)$ with $\delta\le15$, as rules for \texttt{avg[5]} to \texttt{avg[1]}. In particular $M=\delta^2$\,\texttt{avg[5]}.


\begin{thebibliography}{34}%
\makeatletter
\providecommand \@ifxundefined [1]{%
 \@ifx{#1\undefined}
}%
\providecommand \@ifnum [1]{%
 \ifnum #1\expandafter \@firstoftwo
 \else \expandafter \@secondoftwo
 \fi
}%
\providecommand \@ifx [1]{%
 \ifx #1\expandafter \@firstoftwo
 \else \expandafter \@secondoftwo
 \fi
}%
\providecommand \natexlab [1]{#1}%
\providecommand \enquote  [1]{``#1''}%
\providecommand \bibnamefont  [1]{#1}%
\providecommand \bibfnamefont [1]{#1}%
\providecommand \citenamefont [1]{#1}%
\providecommand \href@noop [0]{\@secondoftwo}%
\providecommand \href [0]{\begingroup \@sanitize@url \@href}%
\providecommand \@href[1]{\@@startlink{#1}\@@href}%
\providecommand \@@href[1]{\endgroup#1\@@endlink}%
\providecommand \@sanitize@url [0]{\catcode `\\12\catcode `\$12\catcode
  `\&12\catcode `\#12\catcode `\^12\catcode `\_12\catcode `\%12\relax}%
\providecommand \@@startlink[1]{}%
\providecommand \@@endlink[0]{}%
\providecommand \url  [0]{\begingroup\@sanitize@url \@url }%
\providecommand \@url [1]{\endgroup\@href {#1}{\urlprefix }}%
\providecommand \urlprefix  [0]{URL }%
\providecommand \Eprint [0]{\href }%
\providecommand \doibase [0]{https://doi.org/}%
\providecommand \selectlanguage [0]{\@gobble}%
\providecommand \bibinfo  [0]{\@secondoftwo}%
\providecommand \bibfield  [0]{\@secondoftwo}%
\providecommand \translation [1]{[#1]}%
\providecommand \BibitemOpen [0]{}%
\providecommand \bibitemStop [0]{}%
\providecommand \bibitemNoStop [0]{.\EOS\space}%
\providecommand \EOS [0]{\spacefactor3000\relax}%
\providecommand \BibitemShut  [1]{\csname bibitem#1\endcsname}%
\let\auto@bib@innerbib\@empty
\bibitem [{\citenamefont {Alday}\ \emph
  {et~al.}(2022{\natexlab{a}})\citenamefont {Alday}, \citenamefont {Hansen},\
  and\ \citenamefont {Silva}}]{Alday:2022uxp}%
  \BibitemOpen
  \bibfield  {author} {\bibinfo {author} {\bibfnamefont {L.~F.}\ \bibnamefont
  {Alday}}, \bibinfo {author} {\bibfnamefont {T.}~\bibnamefont {Hansen}},\ and\
  \bibinfo {author} {\bibfnamefont {J.~A.}\ \bibnamefont {Silva}},\ }\bibfield
  {title} {\bibinfo {title} {{AdS} {V}irasoro-{S}hapiro from dispersive sum
  rules},\ }\href {https://doi.org/10.1007/JHEP10(2022)036} {\bibfield
  {journal} {\bibinfo  {journal} {JHEP}\ }\textbf {\bibinfo {volume}
  {2022}}\bibfield  {number} {\bibinfo  {number} { (10)},\ \bibinfo {pages}
  {036}},\ }\Eprint {https://arxiv.org/abs/2204.07542} {2204.07542}
  \BibitemShut {NoStop}%
\bibitem [{\citenamefont {Alday}\ \emph
  {et~al.}(2022{\natexlab{b}})\citenamefont {Alday}, \citenamefont {Hansen},\
  and\ \citenamefont {Silva}}]{Alday:2022xwz}%
  \BibitemOpen
  \bibfield  {author} {\bibinfo {author} {\bibfnamefont {L.~F.}\ \bibnamefont
  {Alday}}, \bibinfo {author} {\bibfnamefont {T.}~\bibnamefont {Hansen}},\ and\
  \bibinfo {author} {\bibfnamefont {J.~A.}\ \bibnamefont {Silva}},\ }\bibfield
  {title} {\bibinfo {title} {{AdS} {V}irasoro-{S}hapiro from single-valued
  periods},\ }\href {https://doi.org/10.1007/JHEP12(2022)010} {\bibfield
  {journal} {\bibinfo  {journal} {JHEP}\ }\textbf {\bibinfo {volume}
  {2022}}\bibfield  {number} {\bibinfo  {number} { (12)},\ \bibinfo {pages}
  {010}},\ }\Eprint {https://arxiv.org/abs/2209.06223} {2209.06223}
  \BibitemShut {NoStop}%
\bibitem [{\citenamefont {Alday}\ \emph {et~al.}(2023)\citenamefont {Alday},
  \citenamefont {Hansen},\ and\ \citenamefont {Silva}}]{Alday:2023jdk}%
  \BibitemOpen
  \bibfield  {author} {\bibinfo {author} {\bibfnamefont {L.~F.}\ \bibnamefont
  {Alday}}, \bibinfo {author} {\bibfnamefont {T.}~\bibnamefont {Hansen}},\ and\
  \bibinfo {author} {\bibfnamefont {J.~A.}\ \bibnamefont {Silva}},\ }\bibfield
  {title} {\bibinfo {title} {Emergent world-sheet for the {AdS}
  {V}irasoro-{S}hapiro amplitude},\ }\href
  {https://doi.org/10.1103/PhysRevLett.131.161603} {\bibfield  {journal}
  {\bibinfo  {journal} {Phys. Rev. Lett.}\ }\textbf {\bibinfo {volume} {131}},\
  \bibinfo {pages} {161603} (\bibinfo {year} {2023})},\ \Eprint
  {https://arxiv.org/abs/2305.03593} {2305.03593} \BibitemShut {NoStop}%
\bibitem [{\citenamefont {Alday}\ and\ \citenamefont
  {Hansen}(2023)}]{Alday:2023mvu}%
  \BibitemOpen
  \bibfield  {author} {\bibinfo {author} {\bibfnamefont {L.~F.}\ \bibnamefont
  {Alday}}\ and\ \bibinfo {author} {\bibfnamefont {T.}~\bibnamefont {Hansen}},\
  }\bibfield  {title} {\bibinfo {title} {The {AdS} {V}irasoro-{S}hapiro
  amplitude},\ }\href {https://doi.org/10.1007/JHEP10(2023)023} {\bibfield
  {journal} {\bibinfo  {journal} {JHEP}\ }\textbf {\bibinfo {volume}
  {2023}}\bibfield  {number} {\bibinfo  {number} { (10)},\ \bibinfo {pages}
  {023}},\ }\Eprint {https://arxiv.org/abs/2306.12786} {2306.12786}
  \BibitemShut {NoStop}%
\bibitem [{\citenamefont {Alday}(2026)}]{Alday:2026fac}%
  \BibitemOpen
  \bibfield  {author} {\bibinfo {author} {\bibfnamefont {L.~F.}\ \bibnamefont
  {Alday}},\ }\href@noop {} {\bibinfo {title} {{Worldsheet Factorisation and
  String Scattering in AdS}}} (\bibinfo {year} {2026}),\ \Eprint
  {https://arxiv.org/abs/2612.28047} {arXiv:2612.28047 [hep-th]} \BibitemShut
  {NoStop}%
\bibitem [{\citenamefont {Ekhammar}\ \emph
  {et~al.}(2026{\natexlab{a}})\citenamefont {Ekhammar}, \citenamefont
  {Georgoudis}, \citenamefont {Gromov},\ and\ \citenamefont
  {Hansen}}]{A3letter}%
  \BibitemOpen
  \bibfield  {author} {\bibinfo {author} {\bibfnamefont {S.}~\bibnamefont
  {Ekhammar}}, \bibinfo {author} {\bibfnamefont {A.}~\bibnamefont
  {Georgoudis}}, \bibinfo {author} {\bibfnamefont {N.}~\bibnamefont {Gromov}},\
  and\ \bibinfo {author} {\bibfnamefont {T.}~\bibnamefont {Hansen}},\
  }\href@noop {} {\bibinfo {title} {{AdS Virasoro-Shapiro Order 3: Return of
  the Integrability}}} (\bibinfo {year} {2026}{\natexlab{a}}),\ \Eprint
  {https://arxiv.org/abs/2612.29535} {arXiv:2612.29535 [hep-th]} \BibitemShut
  {NoStop}%
\bibitem [{\citenamefont {Gromov}\ \emph {et~al.}(2014)\citenamefont {Gromov},
  \citenamefont {Kazakov}, \citenamefont {Leurent},\ and\ \citenamefont
  {Volin}}]{Gromov:2013pga}%
  \BibitemOpen
  \bibfield  {author} {\bibinfo {author} {\bibfnamefont {N.}~\bibnamefont
  {Gromov}}, \bibinfo {author} {\bibfnamefont {V.}~\bibnamefont {Kazakov}},
  \bibinfo {author} {\bibfnamefont {S.}~\bibnamefont {Leurent}},\ and\ \bibinfo
  {author} {\bibfnamefont {D.}~\bibnamefont {Volin}},\ }\bibfield  {title}
  {\bibinfo {title} {Quantum spectral curve for {AdS$_5$/CFT$_4$}},\ }\href
  {https://doi.org/10.1103/PhysRevLett.112.011602} {\bibfield  {journal}
  {\bibinfo  {journal} {Phys. Rev. Lett.}\ }\textbf {\bibinfo {volume} {112}},\
  \bibinfo {pages} {011602} (\bibinfo {year} {2014})},\ \Eprint
  {https://arxiv.org/abs/1305.1939} {1305.1939} \BibitemShut {NoStop}%
\bibitem [{\citenamefont {Gromov}\ \emph {et~al.}(2015)\citenamefont {Gromov},
  \citenamefont {Kazakov}, \citenamefont {Leurent},\ and\ \citenamefont
  {Volin}}]{Gromov:2014caa}%
  \BibitemOpen
  \bibfield  {author} {\bibinfo {author} {\bibfnamefont {N.}~\bibnamefont
  {Gromov}}, \bibinfo {author} {\bibfnamefont {V.}~\bibnamefont {Kazakov}},
  \bibinfo {author} {\bibfnamefont {S.}~\bibnamefont {Leurent}},\ and\ \bibinfo
  {author} {\bibfnamefont {D.}~\bibnamefont {Volin}},\ }\bibfield  {title}
  {\bibinfo {title} {Quantum spectral curve for arbitrary state/operator in
  {AdS$_5$/CFT$_4$}},\ }\href {https://doi.org/10.1007/JHEP09(2015)187}
  {\bibfield  {journal} {\bibinfo  {journal} {JHEP}\ }\textbf {\bibinfo
  {volume} {2015}}\bibfield  {number} {\bibinfo  {number} { (09)},\ \bibinfo
  {pages} {187}},\ }\Eprint {https://arxiv.org/abs/1405.4857} {1405.4857}
  \BibitemShut {NoStop}%
\bibitem [{\citenamefont {Ekhammar}\ \emph
  {et~al.}(2026{\natexlab{b}})\citenamefont {Ekhammar}, \citenamefont
  {Georgoudis},\ and\ \citenamefont {Gromov}}]{Ekhammar:2026sli}%
  \BibitemOpen
  \bibfield  {author} {\bibinfo {author} {\bibfnamefont {S.}~\bibnamefont
  {Ekhammar}}, \bibinfo {author} {\bibfnamefont {A.}~\bibnamefont
  {Georgoudis}},\ and\ \bibinfo {author} {\bibfnamefont {N.}~\bibnamefont
  {Gromov}},\ }\href@noop {} {\bibinfo {title} {Structure constants of planar
  {$\mathcal{N}=4$} {SYM} at any coupling}} (\bibinfo {year}
  {2026}{\natexlab{b}}),\ \Eprint {https://arxiv.org/abs/2611.21843}
  {arXiv:2611.21843 [hep-th]} \BibitemShut {NoStop}%
\bibitem [{\citenamefont {Brown}(2014)}]{Brown:2013gia}%
  \BibitemOpen
  \bibfield  {author} {\bibinfo {author} {\bibfnamefont {F.}~\bibnamefont
  {Brown}},\ }\bibfield  {title} {\bibinfo {title} {Single-valued motivic
  periods and multiple zeta values},\ }\href
  {https://doi.org/10.1017/fms.2014.18} {\bibfield  {journal} {\bibinfo
  {journal} {Forum Math. Sigma}\ }\textbf {\bibinfo {volume} {2}},\ \bibinfo
  {pages} {e25} (\bibinfo {year} {2014})},\ \Eprint
  {https://arxiv.org/abs/1309.5309} {1309.5309} \BibitemShut {NoStop}%
\bibitem [{\citenamefont {Alday}\ \emph
  {et~al.}(2026{\natexlab{a}})\citenamefont {Alday}, \citenamefont {Nocchi},\
  and\ \citenamefont {Sangar{\'e}}}]{Alday:2025bjp}%
  \BibitemOpen
  \bibfield  {author} {\bibinfo {author} {\bibfnamefont {L.~F.}\ \bibnamefont
  {Alday}}, \bibinfo {author} {\bibfnamefont {M.}~\bibnamefont {Nocchi}},\ and\
  \bibinfo {author} {\bibfnamefont {A.~S.}\ \bibnamefont {Sangar{\'e}}},\
  }\bibfield  {title} {\bibinfo {title} {{Stringy KLT Relations on AdS}},\
  }\href {https://doi.org/10.1007/JHEP02(2026)124} {\bibfield  {journal}
  {\bibinfo  {journal} {JHEP}\ }\textbf {\bibinfo {volume} {02}},\ \bibinfo
  {pages} {124}},\ \Eprint {https://arxiv.org/abs/2504.19973} {arXiv:2504.19973
  [hep-th]} \BibitemShut {NoStop}%
\bibitem [{\citenamefont {Alday}\ and\ \citenamefont
  {Hansen}(2026)}]{Alday:2026pij}%
  \BibitemOpen
  \bibfield  {author} {\bibinfo {author} {\bibfnamefont {L.~F.}\ \bibnamefont
  {Alday}}\ and\ \bibinfo {author} {\bibfnamefont {T.}~\bibnamefont {Hansen}},\
  }\href@noop {} {\bibinfo {title} {{AdS} {V}irasoro-{S}hapiro from the
  worldsheet}} (\bibinfo {year} {2026}),\ \Eprint
  {https://arxiv.org/abs/2612.07797} {2612.07797} \BibitemShut {NoStop}%
\bibitem [{\citenamefont {Berkovits}(2000)}]{Berkovits:2000fe}%
  \BibitemOpen
  \bibfield  {author} {\bibinfo {author} {\bibfnamefont {N.}~\bibnamefont
  {Berkovits}},\ }\bibfield  {title} {\bibinfo {title} {{Super Poincare
  covariant quantization of the superstring}},\ }\href
  {https://doi.org/10.1088/1126-6708/2000/04/018} {\bibfield  {journal}
  {\bibinfo  {journal} {JHEP}\ }\textbf {\bibinfo {volume} {04}},\ \bibinfo
  {pages} {018}},\ \Eprint {https://arxiv.org/abs/hep-th/0001035}
  {arXiv:hep-th/0001035} \BibitemShut {NoStop}%
\bibitem [{\citenamefont {Alday}\ \emph
  {et~al.}(2026{\natexlab{b}})\citenamefont {Alday}, \citenamefont {Fleury},
  \citenamefont {Hansen}, \citenamefont {Martins},\ and\ \citenamefont
  {Zavaleta}}]{Alday:2026xfe}%
  \BibitemOpen
  \bibfield  {author} {\bibinfo {author} {\bibfnamefont {L.~F.}\ \bibnamefont
  {Alday}}, \bibinfo {author} {\bibfnamefont {T.}~\bibnamefont {Fleury}},
  \bibinfo {author} {\bibfnamefont {T.}~\bibnamefont {Hansen}}, \bibinfo
  {author} {\bibfnamefont {L.~N.~S.}\ \bibnamefont {Martins}},\ and\ \bibinfo
  {author} {\bibfnamefont {D.}~\bibnamefont {Zavaleta}},\ }\bibfield  {title}
  {\bibinfo {title} {Scattering amplitudes in {AdS$_5\times S^5$} from the pure
  spinor superstring},\ }\href@noop {} {\bibfield  {journal} {\bibinfo
  {journal} {arXiv:2611.29622 [hep-th]}\ } (\bibinfo {year}
  {2026}{\natexlab{b}})},\ \Eprint {https://arxiv.org/abs/2611.29622}
  {2611.29622} \BibitemShut {NoStop}%
\bibitem [{\citenamefont {Basso}(2011)}]{Basso:2011rs}%
  \BibitemOpen
  \bibfield  {author} {\bibinfo {author} {\bibfnamefont {B.}~\bibnamefont
  {Basso}},\ }\bibfield  {title} {\bibinfo {title} {An exact slope for
  {AdS/CFT}},\ }\href@noop {} {\bibfield  {journal} {\bibinfo  {journal}
  {arXiv:1109.3154 [hep-th]}\ } (\bibinfo {year} {2011})},\ \Eprint
  {https://arxiv.org/abs/1109.3154} {1109.3154} \BibitemShut {NoStop}%
\bibitem [{\citenamefont {Julius}\ and\ \citenamefont
  {Sokolova}(2025)}]{Julius:2024ewf}%
  \BibitemOpen
  \bibfield  {author} {\bibinfo {author} {\bibfnamefont {J.}~\bibnamefont
  {Julius}}\ and\ \bibinfo {author} {\bibfnamefont {N.~S.}\ \bibnamefont
  {Sokolova}},\ }\bibfield  {title} {\bibinfo {title} {Unmixing sub-leading
  {R}egge trajectories of {$\mathcal{N}=4$} super-{Y}ang-{M}ills},\ }\href
  {https://doi.org/10.1007/JHEP04(2025)200} {\bibfield  {journal} {\bibinfo
  {journal} {JHEP}\ }\textbf {\bibinfo {volume} {2025}}\bibfield  {number}
  {\bibinfo  {number} { (04)},\ \bibinfo {pages} {200}},\ }\Eprint
  {https://arxiv.org/abs/2409.07529} {2409.07529} \BibitemShut {NoStop}%
\bibitem [{SM(2026)}]{SM}%
  \BibitemOpen
  \href@noop {} {} (\bibinfo {year} {2026}),\ \bibinfo {note} {see Supplemental
  Material below.}\BibitemShut {Stop}%
\bibitem [{\citenamefont {Ekhammar}\ \emph {et~al.}(2024)\citenamefont
  {Ekhammar}, \citenamefont {Gromov},\ and\ \citenamefont
  {Ryan}}]{Ekhammar:2024rfj}%
  \BibitemOpen
  \bibfield  {author} {\bibinfo {author} {\bibfnamefont {S.}~\bibnamefont
  {Ekhammar}}, \bibinfo {author} {\bibfnamefont {N.}~\bibnamefont {Gromov}},\
  and\ \bibinfo {author} {\bibfnamefont {P.}~\bibnamefont {Ryan}},\ }\bibfield
  {title} {\bibinfo {title} {New approach to strongly coupled {$\mathcal{N}=4$}
  {SYM} via integrability},\ }\href {https://doi.org/10.1007/JHEP12(2024)165}
  {\bibfield  {journal} {\bibinfo  {journal} {JHEP}\ }\textbf {\bibinfo
  {volume} {2024}}\bibfield  {number} {\bibinfo  {number} { (12)},\ \bibinfo
  {pages} {165}},\ }\Eprint {https://arxiv.org/abs/2406.02698} {2406.02698}
  \BibitemShut {NoStop}%
\bibitem [{\citenamefont {Basso}\ and\ \citenamefont
  {Georgoudis}(2025)}]{Basso:2025mca}%
  \BibitemOpen
  \bibfield  {author} {\bibinfo {author} {\bibfnamefont {B.}~\bibnamefont
  {Basso}}\ and\ \bibinfo {author} {\bibfnamefont {A.}~\bibnamefont
  {Georgoudis}},\ }\bibfield  {title} {\bibinfo {title} {Exploring structure
  constants in planar {$\mathcal{N}=4$} {SYM}: from small spin to strong
  coupling},\ }\href {https://doi.org/10.1007/JHEP12(2025)119} {\bibfield
  {journal} {\bibinfo  {journal} {JHEP}\ }\textbf {\bibinfo {volume}
  {2025}}\bibfield  {number} {\bibinfo  {number} { (12)},\ \bibinfo {pages}
  {119}},\ }\Eprint {https://arxiv.org/abs/2504.07922} {2504.07922}
  \BibitemShut {NoStop}%
\bibitem [{\citenamefont {Gromov}\ \emph {et~al.}(2024)\citenamefont {Gromov},
  \citenamefont {Hegedus}, \citenamefont {Julius},\ and\ \citenamefont
  {Sokolova}}]{Gromov:2023hzc}%
  \BibitemOpen
  \bibfield  {author} {\bibinfo {author} {\bibfnamefont {N.}~\bibnamefont
  {Gromov}}, \bibinfo {author} {\bibfnamefont {A.}~\bibnamefont {Hegedus}},
  \bibinfo {author} {\bibfnamefont {J.}~\bibnamefont {Julius}},\ and\ \bibinfo
  {author} {\bibfnamefont {N.}~\bibnamefont {Sokolova}},\ }\bibfield  {title}
  {\bibinfo {title} {Fast {QSC} solver: tool for systematic study of
  {$\mathcal{N}=4$} super-{Y}ang-{M}ills spectrum},\ }\href
  {https://doi.org/10.1007/JHEP05(2024)185} {\bibfield  {journal} {\bibinfo
  {journal} {JHEP}\ }\textbf {\bibinfo {volume} {2024}}\bibfield  {number}
  {\bibinfo  {number} { (05)},\ \bibinfo {pages} {185}},\ }\Eprint
  {https://arxiv.org/abs/2306.12379} {2306.12379} \BibitemShut {NoStop}%
\bibitem [{\citenamefont {Velizhanin}(2010)}]{Velizhanin:2010cm}%
  \BibitemOpen
  \bibfield  {author} {\bibinfo {author} {\bibfnamefont {V.~N.}\ \bibnamefont
  {Velizhanin}},\ }\bibfield  {title} {\bibinfo {title} {{Six-Loop Anomalous
  Dimension of Twist-Three Operators in $\mathcal{N}=4$ SYM}},\ }\href
  {https://doi.org/10.1007/JHEP11(2010)129} {\bibfield  {journal} {\bibinfo
  {journal} {JHEP}\ }\textbf {\bibinfo {volume} {11}},\ \bibinfo {pages}
  {129}},\ \Eprint {https://arxiv.org/abs/1003.4717} {arXiv:1003.4717 [hep-th]}
  \BibitemShut {NoStop}%
\bibitem [{\citenamefont {Lenstra}\ \emph {et~al.}(1982)\citenamefont
  {Lenstra}, \citenamefont {Lenstra},\ and\ \citenamefont
  {Lov{\'a}sz}}]{Lenstra:1982}%
  \BibitemOpen
  \bibfield  {author} {\bibinfo {author} {\bibfnamefont {A.~K.}\ \bibnamefont
  {Lenstra}}, \bibinfo {author} {\bibfnamefont {H.~W.}\ \bibnamefont
  {Lenstra}},\ and\ \bibinfo {author} {\bibfnamefont {L.}~\bibnamefont
  {Lov{\'a}sz}},\ }\bibfield  {title} {\bibinfo {title} {{Factoring polynomials
  with rational coefficients}},\ }\href {https://doi.org/10.1007/BF01457454}
  {\bibfield  {journal} {\bibinfo  {journal} {Math. Ann.}\ }\textbf {\bibinfo
  {volume} {261}},\ \bibinfo {pages} {515} (\bibinfo {year}
  {1982})}\BibitemShut {NoStop}%
\bibitem [{\citenamefont {Binder}\ \emph {et~al.}(2019)\citenamefont {Binder},
  \citenamefont {Chester}, \citenamefont {Pufu},\ and\ \citenamefont
  {Wang}}]{Binder:2019jwn}%
  \BibitemOpen
  \bibfield  {author} {\bibinfo {author} {\bibfnamefont {D.~J.}\ \bibnamefont
  {Binder}}, \bibinfo {author} {\bibfnamefont {S.~M.}\ \bibnamefont {Chester}},
  \bibinfo {author} {\bibfnamefont {S.~S.}\ \bibnamefont {Pufu}},\ and\
  \bibinfo {author} {\bibfnamefont {Y.}~\bibnamefont {Wang}},\ }\bibfield
  {title} {\bibinfo {title} {{$\mathcal{N}=4$} super-{Y}ang-{M}ills correlators
  at strong coupling from string theory and localization},\ }\href
  {https://doi.org/10.1007/JHEP12(2019)119} {\bibfield  {journal} {\bibinfo
  {journal} {JHEP}\ }\textbf {\bibinfo {volume} {2019}}\bibfield  {number}
  {\bibinfo  {number} { (12)},\ \bibinfo {pages} {119}},\ }\Eprint
  {https://arxiv.org/abs/1902.06263} {1902.06263} \BibitemShut {NoStop}%
\bibitem [{\citenamefont {Chester}\ and\ \citenamefont
  {Pufu}(2021)}]{Chester:2020dja}%
  \BibitemOpen
  \bibfield  {author} {\bibinfo {author} {\bibfnamefont {S.~M.}\ \bibnamefont
  {Chester}}\ and\ \bibinfo {author} {\bibfnamefont {S.~S.}\ \bibnamefont
  {Pufu}},\ }\bibfield  {title} {\bibinfo {title} {Far beyond the planar limit
  in strongly-coupled {$\mathcal{N}=4$} {SYM}},\ }\href
  {https://doi.org/10.1007/JHEP01(2021)103} {\bibfield  {journal} {\bibinfo
  {journal} {JHEP}\ }\textbf {\bibinfo {volume} {2021}}\bibfield  {number}
  {\bibinfo  {number} { (01)},\ \bibinfo {pages} {103}},\ }\Eprint
  {https://arxiv.org/abs/2003.08412} {2003.08412} \BibitemShut {NoStop}%
\bibitem [{\citenamefont {Alday}\ \emph
  {et~al.}(2024{\natexlab{a}})\citenamefont {Alday}, \citenamefont {Chester},
  \citenamefont {Dorigoni}, \citenamefont {Green},\ and\ \citenamefont
  {Wen}}]{Alday:2023pet}%
  \BibitemOpen
  \bibfield  {author} {\bibinfo {author} {\bibfnamefont {L.~F.}\ \bibnamefont
  {Alday}}, \bibinfo {author} {\bibfnamefont {S.~M.}\ \bibnamefont {Chester}},
  \bibinfo {author} {\bibfnamefont {D.}~\bibnamefont {Dorigoni}}, \bibinfo
  {author} {\bibfnamefont {M.~B.}\ \bibnamefont {Green}},\ and\ \bibinfo
  {author} {\bibfnamefont {C.}~\bibnamefont {Wen}},\ }\bibfield  {title}
  {\bibinfo {title} {Relations between integrated correlators in
  {$\mathcal{N}=4$} supersymmetric {Y}ang-{M}ills theory},\ }\href
  {https://doi.org/10.1007/JHEP05(2024)044} {\bibfield  {journal} {\bibinfo
  {journal} {JHEP}\ }\textbf {\bibinfo {volume} {2024}}\bibfield  {number}
  {\bibinfo  {number} { (05)},\ \bibinfo {pages} {044}},\ }\Eprint
  {https://arxiv.org/abs/2310.12322} {2310.12322} \BibitemShut {NoStop}%
\bibitem [{\citenamefont {Belitsky}\ \emph {et~al.}(2014)\citenamefont
  {Belitsky}, \citenamefont {Hohenegger}, \citenamefont {Korchemsky},
  \citenamefont {Sokatchev},\ and\ \citenamefont
  {Zhiboedov}}]{Belitsky:2013ofa}%
  \BibitemOpen
  \bibfield  {author} {\bibinfo {author} {\bibfnamefont {A.~V.}\ \bibnamefont
  {Belitsky}}, \bibinfo {author} {\bibfnamefont {S.}~\bibnamefont
  {Hohenegger}}, \bibinfo {author} {\bibfnamefont {G.~P.}\ \bibnamefont
  {Korchemsky}}, \bibinfo {author} {\bibfnamefont {E.}~\bibnamefont
  {Sokatchev}},\ and\ \bibinfo {author} {\bibfnamefont {A.}~\bibnamefont
  {Zhiboedov}},\ }\bibfield  {title} {\bibinfo {title} {{Energy-Energy
  Correlations in N=4 Supersymmetric Yang-Mills Theory}},\ }\href
  {https://doi.org/10.1103/PhysRevLett.112.071601} {\bibfield  {journal}
  {\bibinfo  {journal} {Phys. Rev. Lett.}\ }\textbf {\bibinfo {volume} {112}},\
  \bibinfo {pages} {071601} (\bibinfo {year} {2014})},\ \Eprint
  {https://arxiv.org/abs/1311.6800} {arXiv:1311.6800 [hep-th]} \BibitemShut
  {NoStop}%
\bibitem [{\citenamefont {Gon\c{c}alves}(2015)}]{Goncalves:2014ffa}%
  \BibitemOpen
  \bibfield  {author} {\bibinfo {author} {\bibfnamefont {V.}~\bibnamefont
  {Gon\c{c}alves}},\ }\bibfield  {title} {\bibinfo {title} {Four point function
  of {$\mathcal{N}=4$} stress-tensor multiplet at strong coupling},\ }\href
  {https://doi.org/10.1007/JHEP04(2015)150} {\bibfield  {journal} {\bibinfo
  {journal} {JHEP}\ }\textbf {\bibinfo {volume} {2015}}\bibfield  {number}
  {\bibinfo  {number} { (04)},\ \bibinfo {pages} {150}},\ }\Eprint
  {https://arxiv.org/abs/1411.1675} {1411.1675} \BibitemShut {NoStop}%
\bibitem [{\citenamefont {Ren}\ \emph {et~al.}(2026)\citenamefont {Ren},
  \citenamefont {Wang},\ and\ \citenamefont {Wen}}]{Ren:2026zxs}%
  \BibitemOpen
  \bibfield  {author} {\bibinfo {author} {\bibfnamefont {L.}~\bibnamefont
  {Ren}}, \bibinfo {author} {\bibfnamefont {B.}~\bibnamefont {Wang}},\ and\
  \bibinfo {author} {\bibfnamefont {C.}~\bibnamefont {Wen}},\ }\bibfield
  {title} {\bibinfo {title} {Energy-energy correlator from the {AdS}
  {V}irasoro-{S}hapiro amplitude},\ }\href {https://doi.org/10.1103/m9q6-47z2}
  {\bibfield  {journal} {\bibinfo  {journal} {Phys. Rev. D}\ }\textbf {\bibinfo
  {volume} {113}},\ \bibinfo {pages} {106013} (\bibinfo {year} {2026})},\
  \Eprint {https://arxiv.org/abs/2601.05312} {2601.05312} \BibitemShut
  {NoStop}%
\bibitem [{\citenamefont {Jackson}\ \emph {et~al.}(2026)\citenamefont
  {Jackson}, \citenamefont {Ren}, \citenamefont {Wang},\ and\ \citenamefont
  {Wen}}]{Jackson:2026eml}%
  \BibitemOpen
  \bibfield  {author} {\bibinfo {author} {\bibfnamefont {M.}~\bibnamefont
  {Jackson}}, \bibinfo {author} {\bibfnamefont {L.}~\bibnamefont {Ren}},
  \bibinfo {author} {\bibfnamefont {B.}~\bibnamefont {Wang}},\ and\ \bibinfo
  {author} {\bibfnamefont {C.}~\bibnamefont {Wen}},\ }\bibfield  {title}
  {\bibinfo {title} {Energy-energy correlators at strong coupling},\ }\href
  {https://doi.org/10.1007/JHEP10(2026)236} {\bibfield  {journal} {\bibinfo
  {journal} {JHEP}\ }\textbf {\bibinfo {volume} {2026}}\bibfield  {number}
  {\bibinfo  {number} { (10)},\ \bibinfo {pages} {236}},\ }\Eprint
  {https://arxiv.org/abs/2607.21139} {2607.21139} \BibitemShut {NoStop}%
\bibitem [{\citenamefont {Cho}\ \emph {et~al.}(2026)\citenamefont {Cho},
  \citenamefont {Gomide}, \citenamefont {Scheinpflug},\ and\ \citenamefont
  {Yin}}]{Cho:2026kue}%
  \BibitemOpen
  \bibfield  {author} {\bibinfo {author} {\bibfnamefont {M.}~\bibnamefont
  {Cho}}, \bibinfo {author} {\bibfnamefont {J.~a.}\ \bibnamefont {Gomide}},
  \bibinfo {author} {\bibfnamefont {J.}~\bibnamefont {Scheinpflug}},\ and\
  \bibinfo {author} {\bibfnamefont {X.}~\bibnamefont {Yin}},\ }\bibfield
  {title} {\bibinfo {title} {{AdS} leading {R}egge trajectory from string field
  theory},\ }\href@noop {} {\bibfield  {journal} {\bibinfo  {journal}
  {arXiv:2611.31678 [hep-th]}\ } (\bibinfo {year} {2026})},\ \Eprint
  {https://arxiv.org/abs/2611.31678} {2611.31678} \BibitemShut {NoStop}%
\bibitem [{\citenamefont {Gromov}(2025)}]{Wolfbook}%
  \BibitemOpen
  \bibfield  {author} {\bibinfo {author} {\bibfnamefont {N.}~\bibnamefont
  {Gromov}},\ }\href@noop {} {\bibinfo {title} {{Wolfbook: a VS Code extension
  for Wolfram Language notebooks}}},\ \bibinfo {howpublished}
  {\url{https://github.com/vanbaalon/wolfbook}} (\bibinfo {year} {2025}),\
  \bibinfo {note} {available on the VS Code Marketplace and Open
  VSX}\BibitemShut {NoStop}%
\bibitem [{\citenamefont {Gromov}(2026)}]{WolfSym}%
  \BibitemOpen
  \bibfield  {author} {\bibinfo {author} {\bibfnamefont {N.}~\bibnamefont
  {Gromov}},\ }\href@noop {} {\bibinfo {title} {{WolfSym: an exact symbolic
  kernel for theoretical physics}}},\ \bibinfo {howpublished}
  {\url{https://github.com/vanbaalon/WolfSym}} (\bibinfo {year}
  {2026})\BibitemShut {NoStop}%
\bibitem [{\citenamefont {Alday}\ \emph
  {et~al.}(2024{\natexlab{b}})\citenamefont {Alday}, \citenamefont {Hansen},\
  and\ \citenamefont {Nocchi}}]{Alday:2023pzu}%
  \BibitemOpen
  \bibfield  {author} {\bibinfo {author} {\bibfnamefont {L.~F.}\ \bibnamefont
  {Alday}}, \bibinfo {author} {\bibfnamefont {T.}~\bibnamefont {Hansen}},\ and\
  \bibinfo {author} {\bibfnamefont {M.}~\bibnamefont {Nocchi}},\ }\bibfield
  {title} {\bibinfo {title} {High energy string scattering in {AdS}},\ }\href
  {https://doi.org/10.1007/JHEP02(2024)089} {\bibfield  {journal} {\bibinfo
  {journal} {JHEP}\ }\textbf {\bibinfo {volume} {2024}}\bibfield  {number}
  {\bibinfo  {number} { (02)},\ \bibinfo {pages} {089}},\ }\Eprint
  {https://arxiv.org/abs/2312.02261} {2312.02261} \BibitemShut {NoStop}%
\bibitem [{\citenamefont {Caron-Huot}\ \emph {et~al.}(2025)\citenamefont
  {Caron-Huot}, \citenamefont {Coronado},\ and\ \citenamefont
  {Zahraee}}]{Caron-Huot:2024tzr}%
  \BibitemOpen
  \bibfield  {author} {\bibinfo {author} {\bibfnamefont {S.}~\bibnamefont
  {Caron-Huot}}, \bibinfo {author} {\bibfnamefont {F.}~\bibnamefont
  {Coronado}},\ and\ \bibinfo {author} {\bibfnamefont {Z.}~\bibnamefont
  {Zahraee}},\ }\bibfield  {title} {\bibinfo {title} {Bootstrapping
  {$\mathcal{N}=4$} {sYM} correlators using integrability and localization},\
  }\href {https://doi.org/10.1007/JHEP05(2025)220} {\bibfield  {journal}
  {\bibinfo  {journal} {JHEP}\ }\textbf {\bibinfo {volume} {2025}}\bibfield
  {number} {\bibinfo  {number} { (05)},\ \bibinfo {pages} {220}},\ }\Eprint
  {https://arxiv.org/abs/2412.00249} {2412.00249} \BibitemShut {NoStop}%
\end{thebibliography}
\end{document}